\documentclass{JFM-FLM_Au}

\makeatletter
\def\ps@titlepage{\leftskip\z@\let\@mkboth\@gobbletwo\vfuzz=5\p@
  \def\@oddhead{}%
  \def\@evenhead{}%
  \def\@oddfoot{\hbox to \textwidth{\hfill{\cppagefont\thepage}\hfill}}%
  \def\@evenfoot{\hbox to \textwidth{\hfill{\cppagefont\thepage}\hfill}}%
  \def\sectionmark##1{}%
  \def\subsectionmark##1{}%
}
\def\ps@headings{\let\@mkboth\markboth
  \def\@oddhead{\hfill{\itshape\@righttitle}\hfill}%
  \def\@evenhead{\hfill{\itshape\@lefttitle}\hfill}%
  \def\@oddfoot{\hbox to \textwidth{\hfill{\cppagefont\thepage}}}%
  \def\@evenfoot{\hbox to \textwidth{{\cppagefont\thepage}\hfill}}%
  \def\sectionmark##1{\markboth{##1}{}}%
  \def\subsectionmark##1{\markright{##1}}%
}
\def\@maketitle{%
  \newpage
  \vspace*{10\p@}%
  {\flushleft
    {\titlefont\@title \par}%
    \vspace*{18\p@}%
    {\normalfont\authorfont\fontswitch\bfseries\baselineskip=12\p@
      \lowercase{\@author}\par}%
    \vspace*{2\p@}%
    {\normalfont\small\@affiliation \par\vspace*{2pt}}%
    \ifx\@corresau\empty\else{\normalfont\small\@corresau\vskip7pt}\fi
  \par}%
}
\makeatother

\graphicspath{{./figs/}}

\lefttitle{Y. Hirohata and K. Sugiyama}
\righttitle{Inertial focusing and bifurcation dynamics in curved square ducts}

\title{Inertial focusing and bifurcation dynamics of a finite-sized rigid sphere in curved square duct flows}

\author{Yuma Hirohata\aff{1} \and Kazuyasu Sugiyama\aff{1,2}}

\affiliation{\aff{1}Graduate School of Engineering Science, The University of Osaka, Toyonaka, Osaka 560-8531, Japan
\aff{2}RIKEN, 2-1 Hirosawa, Wako, Saitama 351-0198, Japan}

\corresau{Yuma Hirohata, \email{u347300a@ecs.osaka-u.ac.jp}}

\begin{document}
\maketitle

\begin{abstract}
The inertial focusing and bifurcation dynamics of a neutrally buoyant rigid sphere in curved square duct flows are investigated using an immersed boundary method.
For a blockage ratio $\varepsilon = 0.1$, comparisons with small-particle asymptotic theory confirm agreement in the inertia- and vortex-dominated limits, whereas nonlinear coupling between fluid inertia and secondary flows sustains a limit cycle in the intermediate regime.
Simulations at $\varepsilon = 0.2$ across curvature radii and Dean numbers ($De$) reveal four focusing regimes: a stationary vortex-induced equilibrium position (VEP) at strong curvature, limit cycles at moderate curvature and high $De$, a single inner midline equilibrium position (Inner MEP), and Inner--Outer MEP bistability at weak curvature.
Contrary to small-particle theory governed solely by $\kappa$, focusing depends strongly on inertia (Reynolds number $\Rey$ and $De$).
As the curvature effect or $De$ increases, the Inner MEP evolves continuously through a limit cycle to the VEP.
To clarify Inner MEP destabilisation, we decompose the cross-sectional force into straight-duct lift at finite $\Rey$, Stokes Dean drag, and a curved-duct residual force via constrained simulations.
Linear superposition of the $\Rey$-dependent lift and Stokes Dean drag predicts a radial saddle-node bifurcation rather than vertical destabilisation, capturing the $De$-dependent shift of the transition better than $\kappa$ alone.
Constrained simulations in curved ducts reveal an outward radial residual force lowering the transition threshold and a stabilising vertical gradient, confirming radial destabilisation as the primary mechanism.
These results advance the physical understanding of finite-size and inertia effects in curved microchannels.
\end{abstract}

\begin{keywords}
Particle/fluid flow, Microfluidics, Bifurcation
\end{keywords}


\section{Introduction}
\label{sec:Intro}
Finite-sized rigid particles suspended in straight channel flows migrate across streamlines and focus at specific stable equilibrium positions within the channel cross section.
\citet{Segre1961, Segre1962_part2} first reported this behaviour in circular pipes, where neutrally buoyant particles migrate towards an annulus at approximately 0.6 times the tube radius.
This phenomenon is known as the Segr\'e--Silberberg effect or the tubular pinch effect, and is also widely referred to as inertial focusing or inertial migration based on its underlying physical mechanism.
Such lateral migration of particles across streamlines cannot be explained by the classical point-particle approximation or the kinematic reversibility of Stokes flows.
Rather, it fundamentally originates from the nonlinear interaction between the finite particle size and fluid inertia.

\citet{COX_1968} first analytically formulated the lateral migration problem using matched asymptotic expansions, and subsequently \citet{HoLeal1974} calculated the lateral lift force across the channel, theoretically confirming the existence of a stable equilibrium position at approximately 0.6 times the channel half-width.
This theoretical framework was extended to higher Reynolds numbers by \citet{Schonberg1989} and \citet{Asmolov1999}, and experimentally validated by \citet{Matas2004, Matas2009}.
The lateral migration is now primarily understood in terms of two competing inertial lift forces \citep{DiCarlo2009inertial, Zhou2013fundamentals, Amini2014inertial}.
The shear-gradient lift force acts towards the channel walls due to the curvature of the velocity profile, while the wall-induced lift force acts in the opposite direction due to hydrodynamic interactions with the wall.
In straight channels, suspended particles eventually focus at stable equilibrium positions where these two opposing forces balance each other.

In straight rectangular channels, particles focus at discrete positions rather than the continuous Segr\'e--Silberberg annulus observed in circular pipes, exhibiting a two-stage migration towards their final equilibrium states.
In a square duct, particles first migrate towards a square-shaped band known as the pseudo-Segr\'e--Silberberg (pSS) ring \citep{Shichi2017_pSSring}, and subsequently focus at four midline equilibrium positions (MEP).
Furthermore, these equilibrium positions depend strongly on the channel Reynolds number and the blockage ratio.
Theoretical analyses, numerical simulations \citep{Chun2006, Abbas2014, Hood_Lee_Roper_2015}, and experiments \citep{Miura2014inertial, Nakagawa2015, Yamashita2019bifurcation} have demonstrated that particles exhibit rich bifurcation phenomena, including the emergence of additional stable positions along the diagonals (diagonal equilibrium positions, DEP) and at intermediate locations (intermediate equilibrium positions, IEP).

These discrete equilibrium positions enable continuous, high-throughput separation of particles based on size, shape, and deformability without external force fields \citep{DiCarlo2009Particle, martel2014inertial, Stoecklein2019}.
In biomedical applications, this passive approach has been used for the label-free isolation of rare cells, such as circulating tumour cells (CTCs) from blood \citep[e.g.][]{hou2013isolation}, where particle deformability can also shift equilibrium positions relative to those of rigid spheres \citep{Hur2011, Kruger2014, Schaaf2017inertial, Tanaka2022, hirohata2025experimental}.
To further enhance separation performance, various channel geometries beyond straight ducts have been explored, including expansion--contraction arrays or micropillars to induce secondary flows \citep{Bazaz2020computational} and non-rectangular cross sections to control the number of equilibrium positions \citep{Kim2016Inertial}.
However, such complex geometries often rely on empirical trial and error because the underlying fluid mechanics remain difficult to characterise systematically \citep{Amini2014inertial}.

Among the various channel geometries, curved ducts and spiral microchannels are widely utilised to achieve both device miniaturisation and high separation precision \citep{martel2014inertial}.
In curved ducts, centrifugal forces acting on the fluid generate a pair of counter-rotating secondary vortices within the cross section, known as Dean vortices \citep{dean1927xviNote, dean1928lxxii}.
Consequently, in addition to the inertial lift forces, suspended particles experience a Dean drag force induced by this secondary flow.
The interaction between the inertial lift and Dean drag forces alters the cross-sectional migration, reducing the multiple equilibrium positions observed in straight ducts to fewer equilibrium positions or a single focusing stream \citep{Bhagat2008, DiCarlo2009inertial}.
Experimental studies have revealed that the focusing behaviour depends on both the channel curvature and the Reynolds ($\Rey$) or Dean number ($De$), with the equilibrium position varying between the inner and outer walls or particles becoming trapped within the Dean vortices \citep{Martel2012, Martel2013, Guan2013}.

\citet{Harding_Stokes_Bertozzi_2019} theoretically formulated the inertial lift and Dean drag forces acting on a rigid sphere in a curved duct by extending the three-dimensional perturbation expansion of \citet{Hood_Lee_Roper_2015} for straight ducts under the assumptions of low flow velocity and small particle size.
They demonstrated that the cross-sectional equilibrium positions are characterised by a single dimensionless geometric parameter $\kappa$, which represents the relative strength of the Dean drag to the inertial lift and is defined by the duct width $D$, particle diameter $d$, and curvature radius $R_c$.
To reduce the computational cost of evaluating this perturbation formulation, \citet{ha2022dynamics} approximated the resulting force fields using a zero-level fit (ZeLF) to construct a simplified dynamical systems model (ZeLF model) for tracking particle trajectories.
They showed that in a curved square duct, increasing $\kappa$ causes the attractors to transition from four equilibrium positions similar to those in a straight duct at small $\kappa$ ($\kappa \lesssim 10$), to a single equilibrium point near the inner wall at intermediate $\kappa$ ($10 \lesssim \kappa \lesssim 25$), and finally to periodic orbits (limit cycles) within the Dean vortices at large $\kappa$ ($\kappa \gtrsim 25$).
Extending this framework, subsequent studies systematically investigated particle dynamics across various curved duct geometries and revealed rich bifurcation phenomena as the channel curvature and particle size vary \citep{valani2021bifurcations, valani2022bifurcations, valani2024inertial}.

While these theoretical models provide valuable insights into the fundamental bifurcation structures, they are formulated under asymptotic assumptions of small particle size (typically $d/D \lesssim 0.1$) and small particle Reynolds number ($\Rey_p \ll 1$).
Under these assumptions, the cross-sectional force reduces to a linear superposition of the low-$\Rey$ inertial lift and Stokes Dean drag forces.
However, for finite-sized particles at moderate Reynolds or Dean numbers, the inertial lift itself depends strongly on $\Rey$ and this linear superposition no longer holds due to higher-order inertial nonlinearities and finite-size interactions with the channel walls \citep{ekanayake2020lift, ekanayake2021lift} and Dean vortices \citep{harding2023inertial}.
Consequently, it remains unclear how the focusing behaviour deviates from the predictions based solely on $\kappa$ and what hydrodynamic mechanisms govern the resulting transitions.

The present study aims to clarify the inertial focusing dynamics of finite-sized rigid spherical particles in a curved square duct using direct numerical simulations (DNS) based on an immersed boundary method (IBM), which directly resolves the flow field around the particle.
We first examine a small particle ($\varepsilon = d/D = 0.1$) near the upper bound of the asymptotic regime to directly compare the DNS results with the theoretical predictions and assess their validity limit.
Subsequently, for a larger finite-sized particle ($\varepsilon = d/D = 0.2$), we systematically vary the curvature radius ($R_c/D \in [5, 250]$) and the Dean number ($De \in [2, 10]$) to construct a phase diagram of stable cross-sectional attractors.
Furthermore, we decompose the cross-sectional hydrodynamic force and perform a linear stability analysis along the horizontal symmetry plane, supported by constrained DNS in both straight and curved square ducts, to identify the mechanisms underlying the breakdown of $\kappa$-based scaling.
In particular, we evaluate the finite-$\Rey$ straight-duct inertial lift, test linear superposition against the free-particle simulations, and directly evaluate the radial and vertical curved-duct residual forces near the inner midline equilibrium position.

The remainder of this paper is organised as follows.
The governing equations, numerical method, and dimensionless parameters are described in \S\ref{sec:methods}.
The numerical results, including the comparison with the asymptotic theory for small particles and the phase diagram and bifurcation behaviours for finite-sized particles, are presented in \S\ref{sec:results}.
Section \ref{sec:discussion} is devoted to the discussion of the cross-sectional hydrodynamic forces and the mechanisms governing the attractor transitions and bifurcations, and concluding remarks are drawn in \S\ref{sec:conclusions}.

\section{Numerical methods}
\label{sec:methods}

\subsection{Computational domain and coordinate system}
\label{ssec:domain_coord}
\begin{figure}
  \centering
  \includegraphics[width=0.45\linewidth]{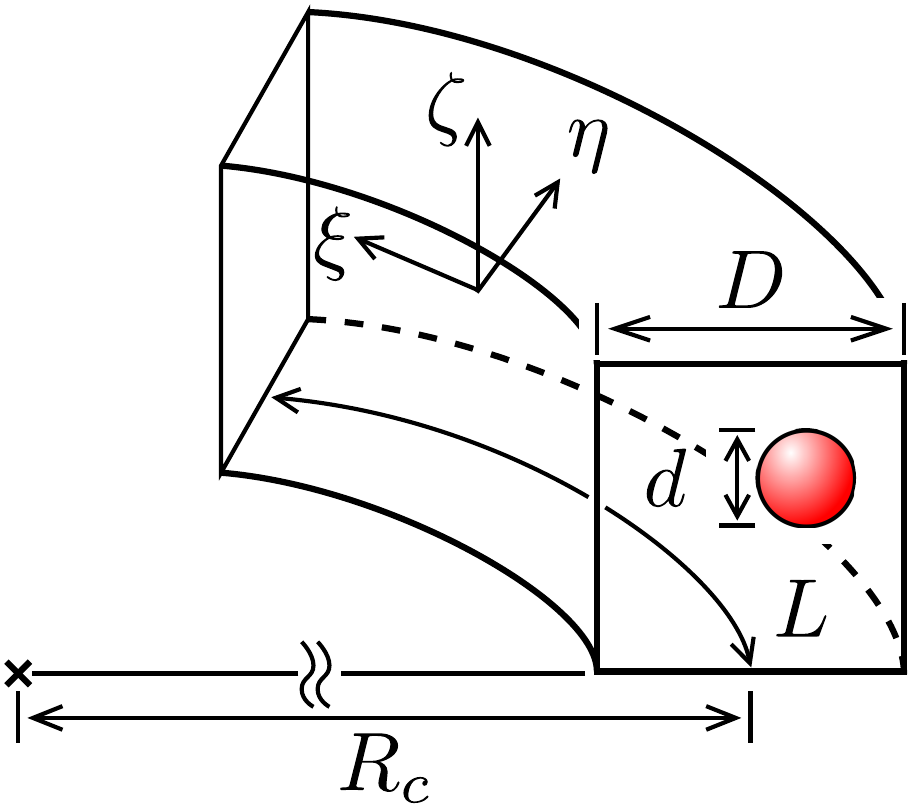}
  \caption{Geometry of the curved square duct in the cylindrical coordinate system $(\xi, \eta, \zeta)$.}
  \label{fig:Curved_duct_schematic}
\end{figure}

We consider a single neutrally buoyant rigid spherical particle suspended in an incompressible Newtonian fluid flowing through a curved square duct of width $D$ and constant radius of curvature $R_c$, as shown in figure \ref{fig:Curved_duct_schematic}.
Using the cylindrical coordinate system $(\xi, \eta, \zeta)$, the computational domain $\Omega$ is defined as
\begin{equation}
  \boldsymbol{x} = (\xi, \eta, \zeta) \in \Omega, \quad \Omega: |\xi| \le \frac{L}{2}, \ |\eta| \le \frac{D}{2}, \ |\zeta| \le \frac{D}{2},
\end{equation}
where $L$ is the streamwise domain length, and $\xi$, $\eta$, and $\zeta$ denote the streamwise, radial (from the inner to the outer wall), and vertical (from the bottom to the top wall) coordinates, respectively.
Letting $\theta = \xi/R_c$ be the azimuthal angle along the duct centreline, the cylindrical coordinates $(\xi, \eta, \zeta)$ are related to the Cartesian coordinates $(x, y, z)$ centred at the axis of curvature by
\begin{equation}
  x = (R_c + \eta)\cos\theta, \quad y = (R_c + \eta)\sin\theta, \quad z = \zeta,
  \label{eq:coord_cyl_to_cart}
\end{equation}
with the corresponding scale factors given by $h_\xi = h = 1 + \eta/R_c$ and $h_\eta = h_\zeta = 1$.

\subsection{Governing equations and fluid--particle coupling}
\label{ssec:gov_eq}
The fluid and the spherical particle of diameter $d$ have identical density ($\rho_f = \rho_s = \rho$).
Letting $\boldsymbol{u} = u_\xi \boldsymbol{e}_\xi + u_\eta \boldsymbol{e}_\eta + u_\zeta \boldsymbol{e}_\zeta$ denote the composite velocity field over the entire domain, the governing continuity and momentum equations are expressed as
\begin{align}
  \boldsymbol{\nabla} \cdot \boldsymbol{u} &= 0, \label{eq:bs_renzoku_rigid} \\
  \rho \frac{\mathrm{D} \boldsymbol{u}}{\mathrm{D} t} &= -\boldsymbol{\nabla} p + \boldsymbol{\nabla} \cdot \boldsymbol{\tau} - \frac{1}{h}\left(\frac{\mathrm{d} P}{\mathrm{d} \xi}\right)_{\mathrm{drive}} \boldsymbol{e}_\xi + \boldsymbol{f}_p, \label{eq:bs_NS_rigid}
\end{align}
where $p$ is the pressure, $\boldsymbol{\tau} = 2\mu \boldsymbol{S}$ is the viscous stress tensor with dynamic viscosity $\mu$ and strain rate tensor $\boldsymbol{S} = \frac{1}{2}\{\boldsymbol{\nabla}\boldsymbol{u} + (\boldsymbol{\nabla}\boldsymbol{u})^\top\}$, and $\boldsymbol{f}_p$ is the body force for coupling the fluid and particle motions.
Following \citet{hirohata2025experimental}, the term $(\mathrm{d} P/\mathrm{d} \xi)_{\mathrm{drive}}$ denotes the constant driving pressure gradient analytically derived from the Poiseuille flow solution in a straight square duct without particles \citep{cornish1928flow},
\begin{equation}
  -\left(\frac{\mathrm{d} P}{\mathrm{d} \xi}\right)_{\mathrm{drive}} = \frac{4 \mu U}{K D^2}, \quad K \approx 0.160577\ldots,
\end{equation}
where $U$ is the characteristic mean streamwise velocity.
As the unit basis vectors $(\boldsymbol{e}_\xi, \boldsymbol{e}_\eta, \boldsymbol{e}_\zeta)$ vary along the streamwise coordinate as $\partial \boldsymbol{e}_\xi/\partial \xi = -\boldsymbol{e}_\eta/R_c$ and $\partial \boldsymbol{e}_\eta/\partial \xi = \boldsymbol{e}_\xi/R_c$, the gradient and divergence operators in $(\xi, \eta, \zeta)$ take the forms
\begin{equation}
  \boldsymbol{\nabla} = \boldsymbol{e}_\xi \frac{1}{h}\frac{\partial}{\partial \xi} + \boldsymbol{e}_\eta \frac{\partial}{\partial \eta} + \boldsymbol{e}_\zeta \frac{\partial}{\partial \zeta}, \quad
  \boldsymbol{\nabla} \cdot \boldsymbol{u} = \frac{1}{h}\frac{\partial u_\xi}{\partial \xi} + \frac{1}{h}\frac{\partial (h u_\eta)}{\partial \eta} + \frac{\partial u_\zeta}{\partial \zeta}.
\end{equation}
To fix the streamwise coordinate of the particle centroid at $\xi_p = 0$ within the periodic domain, the governing equations are solved in a reference frame rotating at the angular velocity of the particle centroid, $\boldsymbol{\Omega}_f = (v_{p,\xi}/(R_c h_p))\boldsymbol{e}_\zeta$ with $h_p = 1 + \eta_p/R_c$, so that the advection velocity is replaced by $\boldsymbol{u}_a = \boldsymbol{u} - (v_{p,\xi} h / h_p)\boldsymbol{e}_\xi$.
Accounting for the spatial variation of the basis vectors and the cancellation between the frame-rotation term $\boldsymbol{\Omega}_f \times \boldsymbol{u}$ and the curvature-term shift (Appendix \ref{app:ibm_cylindrical}), the components of the material derivative $\mathrm{D}\boldsymbol{u}/\mathrm{D}t$ in \eqref{eq:bs_NS_rigid} are given by
\begin{align}
  \left(\frac{\mathrm{D}\boldsymbol{u}}{\mathrm{D}t}\right)_\xi   &= \frac{\partial u_\xi}{\partial t} + (\boldsymbol{u}_a \cdot \boldsymbol{\nabla})u_\xi + \frac{u_\xi u_\eta}{h R_c}, \label{eq:adv_xi} \\
  \left(\frac{\mathrm{D}\boldsymbol{u}}{\mathrm{D}t}\right)_\eta  &= \frac{\partial u_\eta}{\partial t} + (\boldsymbol{u}_a \cdot \boldsymbol{\nabla})u_\eta - \frac{u_\xi^2}{h R_c}, \label{eq:adv_eta} \\
  \left(\frac{\mathrm{D}\boldsymbol{u}}{\mathrm{D}t}\right)_\zeta &= \frac{\partial u_\zeta}{\partial t} + (\boldsymbol{u}_a \cdot \boldsymbol{\nabla})u_\zeta, \label{eq:adv_zeta}
\end{align}
where $\boldsymbol{u}_a \cdot \boldsymbol{\nabla} = (u_\xi/h - v_{p,\xi}/h_p)\partial_\xi + u_\eta \partial_\eta + u_\zeta \partial_\zeta$.
Here, the last term on the right-hand side of \eqref{eq:adv_xi} represents a Coriolis acceleration, whereas the last term in \eqref{eq:adv_eta} represents the centrifugal acceleration that drives the secondary Dean vortices in the cross section.
Similarly, the viscous stress divergence $\boldsymbol{\nabla} \cdot \boldsymbol{\tau}$ in \eqref{eq:bs_NS_rigid} is evaluated in conservative cylindrical form as
\begin{align}
  (\boldsymbol{\nabla} \cdot \boldsymbol{\tau})_\xi   &= \frac{1}{h}\frac{\partial \tau_{\xi\xi}}{\partial \xi} + \frac{1}{h^2}\frac{\partial (h^2 \tau_{\xi\eta})}{\partial \eta} + \frac{\partial \tau_{\xi\zeta}}{\partial \zeta}, \label{eq:visc_xi} \\
  (\boldsymbol{\nabla} \cdot \boldsymbol{\tau})_\eta  &= \frac{1}{h}\frac{\partial \tau_{\xi\eta}}{\partial \xi} + \frac{1}{h}\frac{\partial (h \tau_{\eta\eta})}{\partial \eta} + \frac{\partial \tau_{\eta\zeta}}{\partial \zeta} - \frac{\tau_{\xi\xi}}{h R_c}, \label{eq:visc_eta} \\
  (\boldsymbol{\nabla} \cdot \boldsymbol{\tau})_\zeta &= \frac{1}{h}\frac{\partial \tau_{\xi\zeta}}{\partial \xi} + \frac{1}{h}\frac{\partial (h \tau_{\eta\zeta})}{\partial \eta} + \frac{\partial \tau_{\zeta\zeta}}{\partial \zeta}, \label{eq:visc_zeta}
\end{align}
where the components of the symmetric viscous stress tensor $\tau_{IJ} = 2\mu S_{IJ}$ ($I, J \in \{\xi, \eta, \zeta\}$) are given by
\begin{align}
  S_{\xi\xi} &= \frac{1}{h}\frac{\partial u_\xi}{\partial \xi} + \frac{u_\eta}{h R_c}, \qquad
  S_{\eta\eta} = \frac{\partial u_\eta}{\partial \eta}, \qquad
  S_{\zeta\zeta} = \frac{\partial u_\zeta}{\partial \zeta}, \label{eq:strain_diag} \\
  S_{\xi\eta} &= \frac{1}{2}\left(\frac{1}{h}\frac{\partial u_\eta}{\partial \xi} + h\frac{\partial (u_\xi/h)}{\partial \eta}\right), \quad
  S_{\xi\zeta} = \frac{1}{2}\left(\frac{1}{h}\frac{\partial u_\zeta}{\partial \xi} + \frac{\partial u_\xi}{\partial \zeta}\right), \quad
  S_{\eta\zeta} = \frac{1}{2}\left(\frac{\partial u_\zeta}{\partial \eta} + \frac{\partial u_\eta}{\partial \zeta}\right). \label{eq:strain_offdiag}
\end{align}

The coupling force $\boldsymbol{f}_p$ is evaluated using the immersed boundary method (IBM) \citep{kajishima2001Turbulence}, extending the straight-duct formulation detailed in Appendix A of \citet{hirohata2025experimental} to cylindrical coordinates.
The moving particle is represented on the fixed grid by the rigid volume fraction $\alpha(\boldsymbol{x}) \in [0, 1]$ based on the volume of fluid (VOF) method \citep{hirt1981volume}, smoothed across the interface using a hyperbolic tangent function with a sharpness parameter $\beta = 2$,
\begin{equation}
  \alpha(\boldsymbol{x}) = \frac{1}{2} \left\{ 1 - \tanh \left( \frac{\beta (|\boldsymbol{r}_p| - d/2)}{\Delta} \right) \right\},
\end{equation}
where $\boldsymbol{r}_p = \boldsymbol{x} - \boldsymbol{x}_p$ is the relative position vector to the particle centroid $\boldsymbol{x}_p$ and $\Delta$ is the grid spacing.
Using $\alpha$, the coupling force is given by $\boldsymbol{f}_p = \rho \alpha (\boldsymbol{u}_p - \hat{\boldsymbol{u}})/\Delta t$, where $\hat{\boldsymbol{u}}$ is the unforced intermediate velocity and $\Delta t$ is the time step.
Here, the particle velocity $\boldsymbol{u}_p = \boldsymbol{v}_p + \boldsymbol{\omega}_p \times \boldsymbol{r}_p$ is defined by the translational velocity $\boldsymbol{v}_p$ and rotational velocity $\boldsymbol{\omega}_p$ of the sphere.
To preserve exact conservation of linear and angular momentum in the curvilinear cylindrical coordinate system where the basis vectors vary spatially along $\xi$, the particle kinematics and rigid-body velocity are evaluated through coordinate transformations between cylindrical and Cartesian coordinates, as detailed in Appendix \ref{app:ibm_cylindrical}.

\subsection{Discretisation and boundary conditions}
\label{ssec:discretization}
A staggered grid arrangement is employed for the spatial discretisation of the governing equations, and second-order central finite differences are applied to all spatial derivatives.
For time integration, the Simplified Marker-and-Cell (SMAC) method \citep{amsden1970simplified} is used for pressure--velocity coupling, and the second-order Adams--Bashforth scheme \citep{canuto2012spectral} is applied to both the advection and viscous terms.
Periodic boundary conditions are imposed in the streamwise ($\xi$) direction, while no-slip boundary conditions are imposed on the channel walls in the radial ($\eta$) and vertical ($\zeta$) directions.

\subsection{Dimensionless parameters and computational conditions}
\label{ssec:dimensionless_params}
We define the channel Reynolds number based on the characteristic mean streamwise velocity $U$ and the duct width $D$ as $\Rey = UD/\nu$, where $\nu = \mu/\rho$ is the kinematic viscosity.
Denoting the curvature ratio of the duct as $\lambda = D/R_c$, the Dean number $De$, which characterises the magnitude of the secondary Dean vortices, is defined as \citep{berger1983flow}
\begin{equation}
  De = \Rey \sqrt{\frac{\lambda}{2}} = \Rey \sqrt{\frac{D}{2 R_c}}.
\end{equation}
The dimensionless particle size is represented by the blockage ratio $\varepsilon = d/D$, and the particle Reynolds number is defined as $\Rey_p = \Rey \, \varepsilon^2 = \Rey (d/D)^2$.
Furthermore, the dimensionless geometric parameter $\kappa$ introduced by \citet{Harding_Stokes_Bertozzi_2019} and \citet{ha2022dynamics} is expressed in terms of the present dimensionless parameters as $\kappa = 2 D^4 / (d^3 R_c) = 2 \lambda / \varepsilon^3$.
In the present study, $De$ and $R_c/D$ (or $\lambda$) are varied independently to systematically investigate their effects on the particle equilibrium positions and bifurcation dynamics.

In the following sections, the cross-sectional coordinates and time are normalised by the duct half-width $D/2$ and the characteristic mean streamwise velocity $U$ as
\begin{equation}
  \eta^* = \frac{\eta}{D/2}, \quad \zeta^* = \frac{\zeta}{D/2}, \quad t^* = \frac{t U}{D/2}.
\end{equation}
Under this normalisation, the channel walls correspond to $\eta^* = \pm 1$ (where $\eta^* = -1$ is the inner wall and $\eta^* = 1$ is the outer wall) and $\zeta^* = \pm 1$ (the bottom and top walls).

The computational domain is discretised using uniform grids of $N_\xi \times N_\eta \times N_\zeta = 256 \times 128 \times 128$ for $\varepsilon = 0.1$ ($L = 2D$) and $256 \times 64 \times 64$ for $\varepsilon = 0.2$ ($L = 4D$), with grid spacing $\Delta = \Delta\xi = \Delta\eta = \Delta\zeta$.
In both cases, the spatial resolution across the particle diameter is $d/\Delta = 12.8$, satisfying the criterion ($d/\Delta \ge 10$) established by \citet{Nakagawa2015}.
The streamwise domain length is set to $L = 20d$ to avoid periodic wake interactions.
The IBM formulation for a rigid sphere in a straight square duct was validated in \citet{hirohata2025experimental}, and the present curved-duct flow solver for the single-phase secondary Dean flow is validated in Appendix \ref{app:validation} against the benchmark results of \citet{harding2022new} and \citet{bayat2017semi}.

\subsection{Characteristics of the undisturbed curved-duct flow}
\label{ssec:undisturbed_flow}
\begin{figure}
  \centering
  \includegraphics[width=\linewidth]{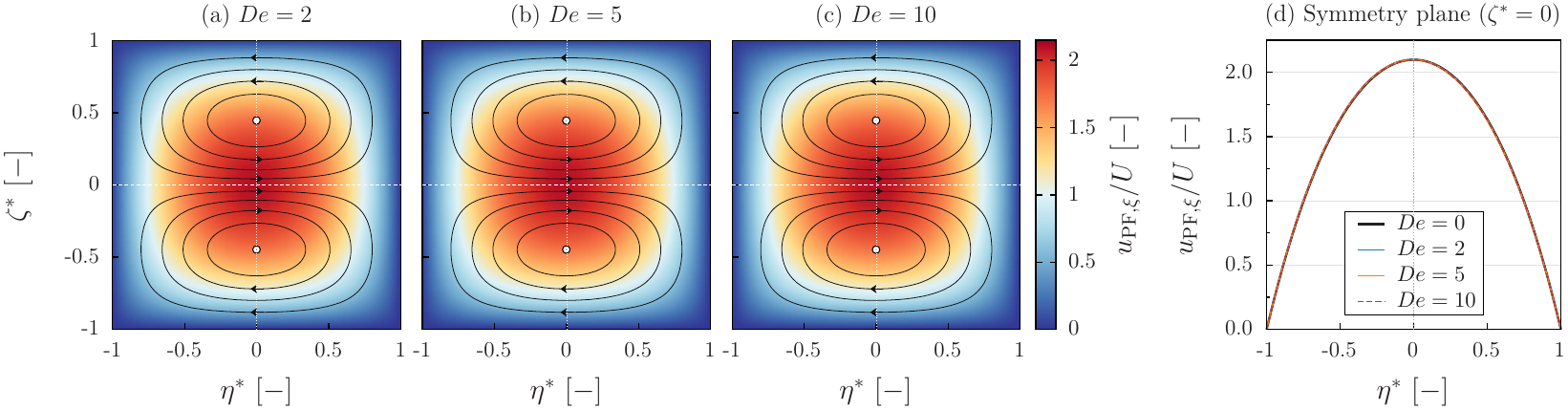}
  \caption{Undisturbed single-phase flow fields at $R_c/D = 50$ for (a) $De = 2$, (b) $De = 5$, and (c) $De = 10$, showing contours of the normalised streamwise velocity $u_{\mathrm{PF},\xi}/U$ together with cross-sectional secondary flow streamlines and vortex centres (white circles). (d) Streamwise velocity profiles along the horizontal symmetry plane ($\zeta^* = 0$) compared with the straight square-duct profile ($De = 0$).}
  \label{fig:sec24_cross_section_Rc0050}
\end{figure}

Before examining particle migration, we briefly summarise the characteristics of the undisturbed single-phase flow in the curved duct over the present parameter space ($R_c/D \in [5, 250]$, $De \in [2, 10]$), denoting its velocity field by $\boldsymbol{u}_{\mathrm{PF}} = (u_{\mathrm{PF},\xi}, u_{\mathrm{PF},\eta}, u_{\mathrm{PF},\zeta})$.
Figure \ref{fig:sec24_cross_section_Rc0050}(a--c) shows the cross-sectional contours of the normalised primary axial velocity $u_{\mathrm{PF},\xi}/U$ together with the secondary Dean vortex streamlines at $R_c/D = 50$ for $De = 2, 5,$ and $10$.
In all cases, centrifugal forces drive a symmetric pair of counter-rotating Dean vortices, flowing outward from the inner wall ($\eta^* = -1$) towards the outer wall ($\eta^* = 1$) along the horizontal symmetry plane ($\zeta^* = 0$) and returning along the top and bottom walls.
Notably, across $De = 2\text{--}10$, both the cross-sectional streamline topology and the axial velocity distribution remain almost unchanged.
As shown by the axial velocity profiles along the symmetry plane in figure \ref{fig:sec24_cross_section_Rc0050}(d), the profiles in the curved duct at $De = 2, 5,$ and $10$ collapse onto the Poiseuille profile of a straight square duct ($De = 0$), demonstrating that outward skewing of the primary axial flow by secondary convection is negligible within the present $De$ range.

\begin{figure}
  \centering
  \includegraphics[width=\linewidth]{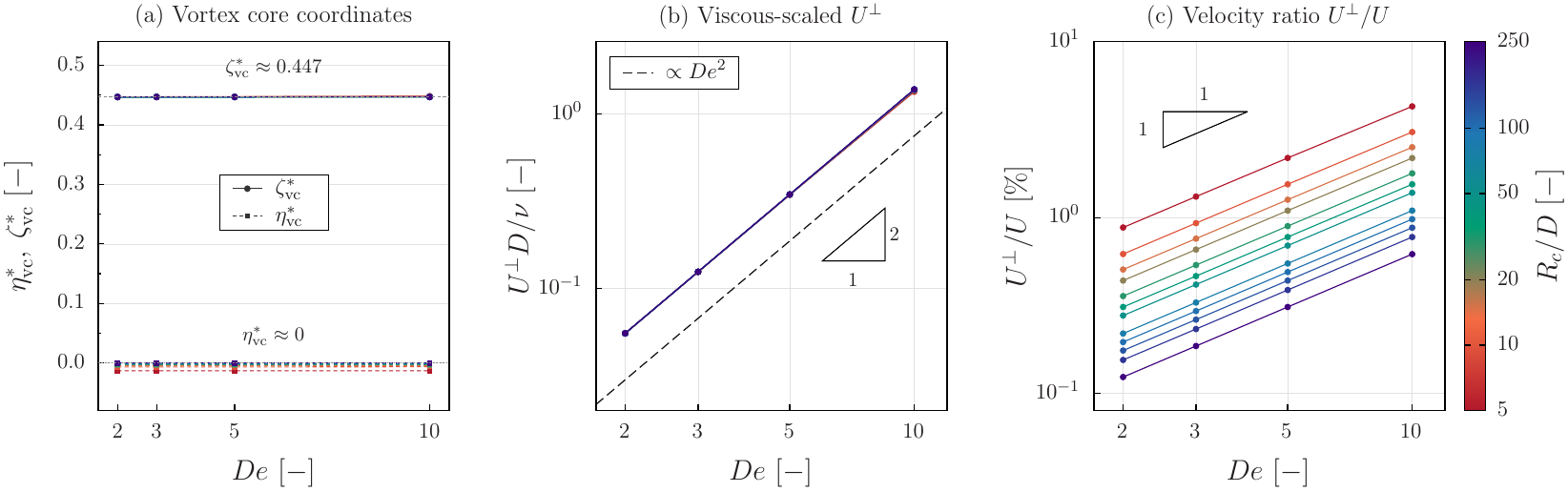}
  \caption{Dependence of the undisturbed secondary Dean flow on $De$ and $R_c/D$ across $R_c/D \in [5, 250]$ and $De \in [2, 10]$: (a) dimensionless vortex core coordinates $(\eta_{\mathrm{vc}}^*, \zeta_{\mathrm{vc}}^*)$, (b) secondary flow speed $U^\perp$ averaged over the cross section and normalised by $\nu/D$ ($U^\perp D/\nu$), showing collapse onto the $De^2$ scaling, and (c) secondary-to-primary velocity ratio $U^\perp/U$.}
  \label{fig:sec24_vortex_core_and_Uperp_vs_De}
\end{figure}

The quantitative dependence of the secondary flow on $De$ and $R_c/D$ is summarised in figure \ref{fig:sec24_vortex_core_and_Uperp_vs_De}.
The Dean vortex core remains essentially fixed near $(\eta_{\mathrm{vc}}^*, \zeta_{\mathrm{vc}}^*) \approx (0, \pm 0.447)$ independent of both $De$ and $R_c/D$ (figure \ref{fig:sec24_vortex_core_and_Uperp_vs_De}a).
As shown in figure \ref{fig:sec24_vortex_core_and_Uperp_vs_De}(b), the secondary flow speed $U^\perp$ averaged over the cross section and normalised by the viscous velocity scale $\nu/D$ collapses onto a single curve satisfying $U^\perp D/\nu \propto De^2$ across all $R_c/D$.
As seen in figure \ref{fig:Validate_PureFluid_vsHarding} (Appendix \ref{app:validation}), this $De^2$ scaling holds up to $De \approx 10$ and breaks down only at higher Dean numbers ($De > 10$).
Relative to the mean streamwise velocity $U$, the secondary flow magnitude $U^\perp/U$ varies with both $R_c/D$ and $De$, remaining within $0.1\%\text{--}4.3\%$ and scaling linearly with $De$ at each fixed curvature (figure \ref{fig:sec24_vortex_core_and_Uperp_vs_De}c).
Thus, the present parameter range ($De \in [2, 10]$) lies entirely within this weakly inertial Dean regime.

\section{Results}
\label{sec:results}

\subsection{Comparison with the asymptotic theory for small particles}
\label{ssec:compare_small_particle}
\begin{figure}
  \centering
  \includegraphics[width=\linewidth]{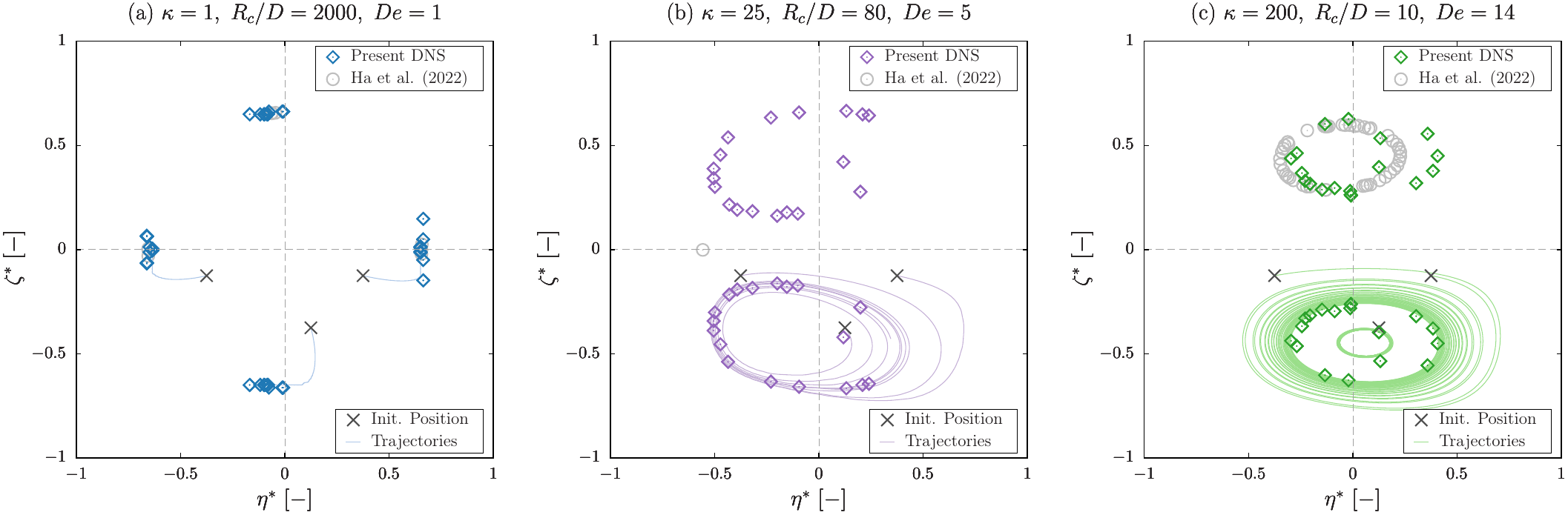}
  \caption{Comparison of the cross-sectional particle distributions and transient trajectories obtained from the present DNS with the theoretical predictions of \citet{ha2022dynamics} for a dimensionless particle diameter $\varepsilon = d/D = 0.1$ at different values of $\kappa$: (a) $\kappa = 1$ ($R_c/D = 2000, De = 1$), (b) $\kappa = 25$ ($R_c/D = 80, De = 5$), and (c) $\kappa = 200$ ($R_c/D = 10, De = 14$). The upper half ($\zeta^* > 0$) displays the final asymptotic states of the present DNS (diamonds) and the asymptotic model (grey circles). The lower half ($\zeta^* < 0$) illustrates the transient focusing dynamics through trajectories (solid lines) originating from initial positions at $(\eta^*_0, \zeta^*_0) = (0.375, -0.125), (0.125, -0.375)$, and $(-0.375, -0.125)$ (crosses) towards the final attractors.}
  \label{fig:vsHa2022_wizTrajectories_all}
\end{figure}

We first examine a small blockage ratio of $\varepsilon = d/D = 0.1$, which lies near the upper bound of the regime where the asymptotic theory of \citet{Harding_Stokes_Bertozzi_2019} and \citet{ha2022dynamics} is considered applicable.
In their ZeLF model, particle trajectories are computed in the asymptotic limit ($\varepsilon \ll 1$, $\Rey_p \to 0$) by linearly superposing the inertial lift field in a straight duct and the secondary Dean drag field under a quasi-steady assumption, so that the cross-sectional dynamics is governed solely by $\kappa = 2D^4/(d^3 R_c)$ independent of the flow rate.
Figure \ref{fig:vsHa2022_wizTrajectories_all} compares the particle trajectories and focusing positions obtained from the present DNS with the theoretical predictions at $\varepsilon = 0.1$ across three representative regimes: the regime dominated by inertial lift ($\kappa = 1$), the regime dominated by Dean drag ($\kappa = 200$), and the intermediate regime where both forces are comparable ($\kappa = 25$).

For $\kappa = 1$ (figure \ref{fig:vsHa2022_wizTrajectories_all}a), where the inertial lift is dominant, the DNS results show good agreement with the theoretical model.
As predicted by the asymptotic model, particles focus at four stable equilibrium positions near the centres of the four channel walls, closely resembling the MEPs in a straight square duct.
Due to the weak secondary flow induced by the channel curvature, the top and bottom equilibrium positions, which lie on the vertical centreline ($\eta^* = 0$) in a straight duct, shift slightly towards the inner wall ($\eta^* < 0$).

For $\kappa = 200$ (figure \ref{fig:vsHa2022_wizTrajectories_all}c), where the Dean drag is dominant, particles are entrained by the Dean vortices and undergo periodic orbital motion along a closed limit cycle, qualitatively consistent with the theoretical prediction.
Nevertheless, the full DNS captures finite-size effects absent in the asymptotic model, such as a slight outward displacement of the orbit and a subtle sensitivity of the trajectory to the initial position.

For $\kappa = 25$ (figure \ref{fig:vsHa2022_wizTrajectories_all}b), where the inertial lift and the Dean drag compete, the DNS results differ qualitatively from the theoretical prediction.
Whereas the asymptotic model predicts that all particles focus at a single equilibrium point near the inner wall ($\eta^* < 0, \zeta^*\approx 0$), the DNS yields sustained periodic motion along a limit cycle.
This indicates that the bifurcation from single-point focusing to an orbital limit cycle occurs at a lower $\kappa$ than predicted by the linear superposition model.

A shift in the bifurcation threshold with particle size was also noted by \citet{Harding_Stokes_Bertozzi_2019}.
The asymptotic model was considered applicable up to $\varepsilon \approx 0.1$, which represents the practical lower limit for our DNS to maintain sufficient particle resolution at a feasible computational cost.
These results indicate that finite-size effects are already significant at $\varepsilon = 0.1$, leading to qualitative discrepancies with the asymptotic model.
In the following, we investigate a larger blockage ratio of $\varepsilon = 0.2$ to systematically clarify the transitions of focusing patterns for finite-sized particles.

\subsection{Focusing patterns and quantitative classification for finite-sized particles}
\label{ssec:classification_d02}
As shown in \S \ref{ssec:compare_small_particle}, finite-size and finite-inertia effects already begin to influence the focusing dynamics at $\varepsilon = 0.1$, leading to deviations from the small-particle asymptotic limit ($\varepsilon \ll 1, \Rey_p \ll 1$).
In practical microfluidic separation devices, finite-sized particles are widely targeted to achieve high throughput and efficient separation \citep{DiCarlo2007, martel2014inertial}.
In such systems, fluid--particle interactions become significant as the particle perturbs the surrounding flow, resulting in focusing dynamics distinct from the small particle limit.

We therefore fix the blockage ratio at a representative value of $\varepsilon = d/D = 0.2$ and perform systematic DNS over a broad parameter space of dimensionless radii of curvature $R_c/D \in [5, 250]$ and Dean numbers $De \in [2, 10]$.
For each condition, a single particle is released independently from each of six initial positions, $(\eta^*_0, \zeta^*_0) = (\pm 0.125, 0.375),(\pm 0.625, 0.125)$, and $(\pm 0.625, 0.625)$, in the upper half of the cross section ($\zeta^* > 0$) owing to top--bottom flow symmetry.
Here, the representative focusing patterns are first described to establish objective criteria for their classification, followed by the comprehensive phase diagram and state transitions in \S \ref{ssec:phase_diagram_all}.

\subsubsection{Representative focusing patterns in the cross section}
\label{sssec:rep_patterns}
\begin{figure}
  \centering
  \includegraphics[width=\linewidth]{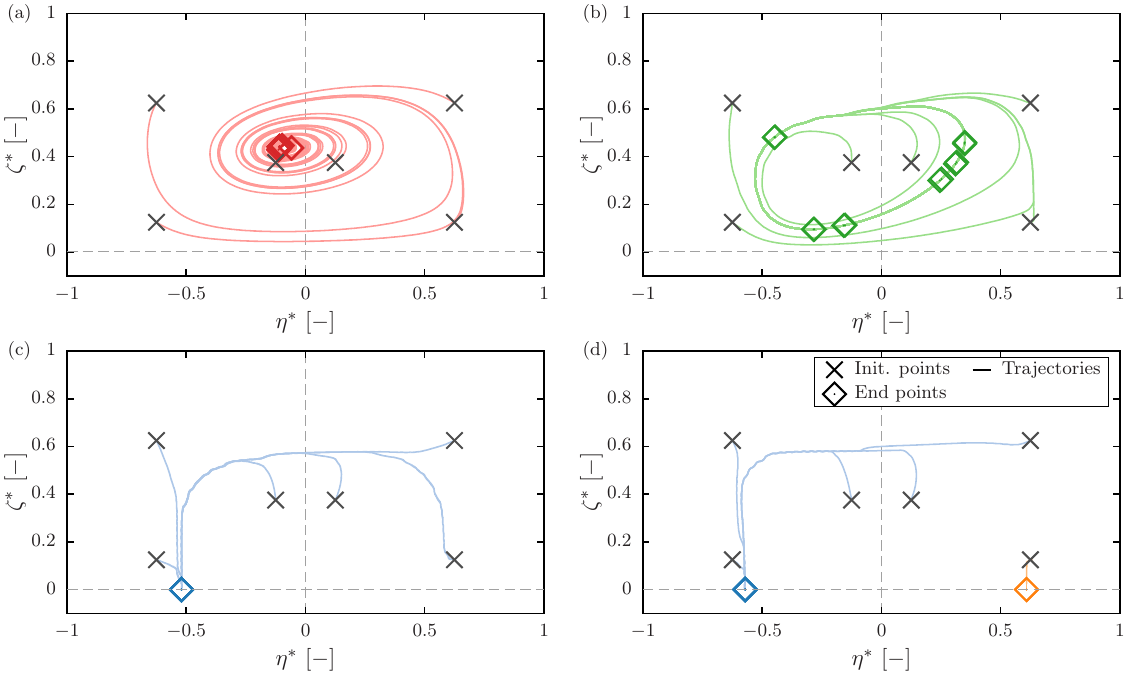}
  \caption{Representative cross-sectional particle trajectories and asymptotic focusing states for a finite-sized particle ($\varepsilon = 0.2$): (a) vortex-induced equilibrium position (VEP) trapping ($R_c/D = 5, De = 10$), (b) limit cycle orbital motion ($R_c/D = 50, De = 10$), (c) unique Inner MEP focusing ($R_c/D = 50, De = 3$), and (d) bistable focusing with coexisting Inner and Outer MEPs depending on the initial position ($R_c/D = 160, De = 5$). Crosses ($\times$) and diamonds ($\diamond$) denote the initial positions and final states, respectively, and solid lines indicate the transient trajectories.}
  \label{fig:representative_trajectories_d02}
\end{figure}

Based on the particle trajectories obtained in the present simulations, the focusing dynamics of finite-sized particles ($\varepsilon = 0.2$) are classified into four representative attractor regimes, as illustrated in figure \ref{fig:representative_trajectories_d02}.

Under strong curvature conditions ($R_c/D = 5, De = 10$, figure \ref{fig:representative_trajectories_d02}a), all particles are entrained by the Dean vortex and spiral inward towards the vortex core.
We refer to this focusing state as the vortex-induced equilibrium position (VEP).
In contrast to the periodic limit cycle observed in the vortex dominated limit for small particles ($d/D = 0.1$, figure \ref{fig:vsHa2022_wizTrajectories_all}c), a stationary point near the vortex centre appears to act as a stable attractor for finite-sized particles.

At moderate curvature ($R_c/D = 50, De = 10$, figure \ref{fig:representative_trajectories_d02}b), particles do not converge to a fixed point.
Instead, a closed periodic orbit (a limit cycle) is formed, circulating within the cross section.
Although the Dean number is identical to that in figure \ref{fig:representative_trajectories_d02}(a), the larger curvature radius corresponds to a higher Reynolds number ($\Rey = 100$ compared with $31.6$ in (a)), suggesting that the increased fluid inertia counteracts inward entrainment towards the VEP and sustains the limit cycle.

At a lower Dean number for the same curvature ($R_c/D = 50, De = 3$, figure \ref{fig:representative_trajectories_d02}c), all particles converge to a single equilibrium position located near the inner wall on the horizontal symmetry plane ($\eta^* \approx -0.5, \zeta^* = 0$), referred to as the Inner MEP.
The reduction in $De$ weakens the secondary flow, allowing the particle to be captured at the near-wall equilibrium position rather than continuously circulating across the cross section.
This single stream focusing represents the ideal operational regime widely exploited in microfluidic cell and particle separation devices \citep{Bhagat2008, hou2013isolation}.

Under even weaker curvature ($R_c/D = 160, De = 5$, figure \ref{fig:representative_trajectories_d02}d), bistability emerges.
While the Inner MEP remains the primary attractor, particles released near the outer wall converge to a second equilibrium position on the horizontal symmetry plane (the Outer MEP, $\eta^* \approx 0.6, \zeta^* = 0$).
This demonstrates that the focusing state can depend on the initial particle position under the same flow conditions.

Thus, the finite-sized particle exhibits a wide variety of focusing behaviours, ranging from fixed-point trapping to periodic orbital motion and the coexistence of multiple equilibrium positions.
To quantitatively identify these regimes across the parameter space and construct a phase diagram, we introduce objective classification criteria based on statistical and periodic trajectory metrics in \S \ref{sssec:quant_criteria}.

\subsubsection{Quantitative classification criteria}
\label{sssec:quant_criteria}
To objectively identify the focusing state from the diverse trajectories described above, we introduce a two-stage classification procedure combining the spatial fluctuation amplitude and the autocorrelation function.

First, to determine whether a trajectory has converged to a fixed point, we evaluate the cross-sectional standard deviation $\sigma$ over the final 10\% of the simulation duration, $\Delta t_{\mathrm{eval}}^* = [0.9 t_{\mathrm{end}}^*, t_{\mathrm{end}}^*]$, as
\begin{equation}
  \sigma = \sqrt{\sigma_\eta^2 + \sigma_\zeta^2} = \sqrt{\langle (\eta^* - \bar{\eta}^*)^2 \rangle + \langle (\zeta^* - \bar{\zeta}^*)^2 \rangle}, \label{eq:def_sigma}
\end{equation}
where $\bar{\eta}^*$ and $\bar{\zeta}^*$ are the time-averaged coordinates over $\Delta t_{\mathrm{eval}}^*$, and $\langle \cdot \rangle$ denotes the time average.
Near bifurcation boundaries between focusing regimes, trajectories may exhibit subtle transitions from a stationary point to a small amplitude periodic orbit.
It is computationally challenging to strictly separate these two states, as the orbital amplitude can be extremely small and the transition may occur over an extended timescale.
From a practical perspective, however, the distinction between a stationary point and a small amplitude orbit is of minor consequence when the motion remains much smaller than the particle size.
We therefore adopt a criterion in which a trajectory is regarded as converged to a fixed point if its physical fluctuation amplitude does not exceed one quarter of the particle radius (corresponding to $d/8$), namely
\begin{equation}
  \frac{\sigma}{\varepsilon} \le 0.25.
\end{equation}
Trajectories satisfying this point-focusing criterion are geometrically categorised according to their time-averaged coordinates $(\bar{\eta}^*, \bar{\zeta}^*)$.
Along the horizontal symmetry plane ($|\bar{\zeta}^*| \le 0.10$), particles near the inner wall ($\bar{\eta}^* < -0.30$) are classified as the Inner MEP, whereas those near the outer wall ($\bar{\eta}^* > 0.30$) are classified as the Outer MEP.
Similarly, equilibrium positions near the top and bottom walls ($|\bar{\zeta}^*| \ge 0.50$) are categorised as Top or Bottom MEP, although no such states are observed in the present parameter space.
Excluding these wall regions, stationary equilibrium points located within the interior of the cross section are classified as the vortex-induced equilibrium position (VEP).

Second, for trajectories that do not satisfy the point-focusing criterion, we test for periodicity using the normalised autocorrelation function of the vertical fluctuation $\zeta' = \zeta^* - \langle \zeta^* \rangle$,
\begin{equation}
  R(\tau) = \frac{\langle \zeta'(t^*) \zeta'(t^* + \tau) \rangle}{\langle {\zeta'}^2 \rangle}, \label{eq:autocorrelation}
\end{equation}
where $\langle \cdot \rangle$ denotes the time average over the evaluation window.
A trajectory is classified as a limit cycle if the first positive peak of the autocorrelation function at non-zero lag ($\tau > 0$) satisfies
\begin{equation}
  R_{\mathrm{peak}} \ge 0.60.
\end{equation}
To exclude the influence of initial transients, $R(\tau)$ is evaluated across multiple trailing time windows of length $\Delta t_{\mathrm{win}}$ spanning the final 10\% to 50\% of the simulation duration.
Furthermore, to avoid spurious peak detections over excessively short intervals, the evaluation window is required to contain at least one full oscillation period $T_{\mathrm{peak}}$ (corresponding to the lag at $R_{\mathrm{peak}}$),
\begin{equation}
  \Delta t_{\mathrm{win}} \ge T_{\mathrm{peak}}. \label{eq:window_period}
\end{equation}
Trajectories that satisfy neither the point-focusing criterion nor the periodicity criterion are categorised as unconverged.

\subsection{Phase diagram and trajectory transitions of finite-sized particles}
\label{ssec:phase_diagram_all}
Applying the objective classification criteria established in \S \ref{ssec:classification_d02}, we now map the asymptotic focusing states of finite-sized particles ($\varepsilon = 0.2$) across the entire computed parameter space.
We first present the phase diagram in the $(R_c/D, De)$ plane to overview macroscopic transition trends with varying $R_c/D$ and $De$ (\S \ref{sssec:phase_diagram}), followed by a detailed examination of how cross-sectional trajectories continuously deform across these regimes (\S \ref{sssec:phase_diagram_specific_patterns}).
Finally, the bifurcation structure is examined in terms of the geometric parameter $\kappa$ and the Reynolds number $\Rey$ (\S \ref{sssec:bifurcation_compare_ha2022}).

\subsubsection{Phase diagram and macroscopic state transitions}
\label{sssec:phase_diagram}
\begin{figure}
  \centering
  \includegraphics[width=0.72\linewidth]{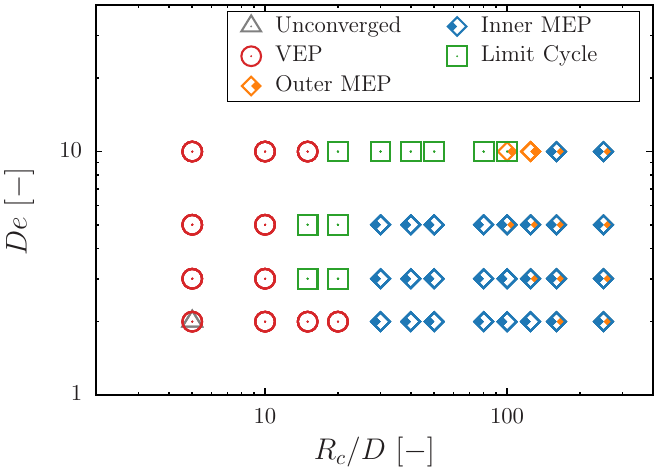}
  \caption{Phase diagram of particle focusing states in the $(R_c/D, De)$ parameter space for $\varepsilon = 0.2$. Symbols denote the attractors: red open circles for VEP, green open squares for limit cycle, blue left-half-filled diamonds for Inner MEP, orange right-half-filled diamonds for Outer MEP, and grey open triangles for unconverged states. Bistable regimes are indicated by overlapping symbols.}
  \label{fig:PhaseDiagram_first}
\end{figure}

Figure \ref{fig:PhaseDiagram_first} shows the resulting phase diagram in the $(R_c/D, De)$ parameter space, obtained by classifying the trajectories computed from the six initial positions according to the criteria defined in \S \ref{sssec:quant_criteria}.

The VEP dominates the strong-curvature regime (small $R_c/D$), with the focusing pattern systematically transitioning to limit cycles at intermediate curvatures, and finally to the MEPs in the weak-curvature regime (large $R_c/D$).
In particular, at low Dean numbers (e.g. $De = 2$), relaxing the curvature causes a direct transition from the VEP to single Inner MEP focusing, followed by a bistable regime where the Inner and Outer MEPs coexist depending on the initial particle position.

Variations with respect to $De$ reveal that, even at a fixed channel geometry (constant $R_c/D$), the focusing state transitions significantly with flow inertia.
For instance, at moderate curvatures, increasing $De$ induces limit cycle oscillations, which expand across a wide range of $R_c/D = 20$--$100$ at $De = 10$.
Furthermore, increasing $De$ extends the emergence of the Outer MEP to smaller curvature radii.
The threshold curvature radius decreases from $R_c/D = 160$ for $De = 2$, to $125$ for $De = 3$, and to $100$ for $De \ge 5$, whereas no Outer MEP appears at $R_c/D \le 80$.
Most notably, at $De = 10$, relaxing the curvature produces a more complex sequence of transitions.
Beyond the limit cycle regime ($R_c/D = 20$--$80$), bistability between a limit cycle and the Outer MEP emerges at $R_c/D = 100$, followed by Outer MEP focusing alone at $R_c/D = 125$, before settling into Inner--Outer MEP bistability at $R_c/D \ge 160$.
As these transitional states are confined to a narrow parameter window, subsequent analyses focus on the primary transitions between the VEP, limit cycles, and MEPs.

\subsubsection{Nonlinear trajectory transitions specific to finite-sized particles}
\label{sssec:phase_diagram_specific_patterns}
Building on the macroscopic trends observed in the phase diagram, we next examine in detail how the cross-sectional particle trajectories continuously deform across phase transitions.

\begin{figure}
  \centering
  \includegraphics[width=1.0\linewidth]{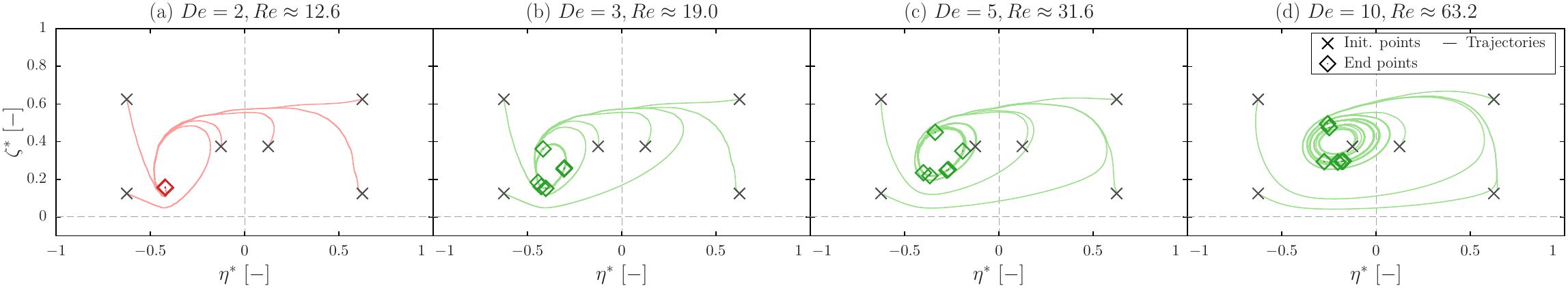}
  \caption{Cross-sectional trajectories of a finite-sized particle ($\varepsilon = 0.2$) for a fixed dimensionless curvature radius $R_c/D = 20$ at different Dean numbers: (a) $De = 2$ ($\Rey \approx 12.6$), (b) $De = 3$ ($\Rey \approx 19.0$), (c) $De = 5$ ($\Rey \approx 31.6$), and (d) $De = 10$ ($\Rey \approx 63.2$). Initial positions and final converged states are denoted by crosses ($\times$) and diamonds ($\diamond$), respectively, and solid lines represent the particle trajectories. Colours indicate distinct focusing states: VEP (red) and limit cycle (green).}
  \label{fig:Traj_Rc0020_DeAll}
\end{figure}

Figure \ref{fig:Traj_Rc0020_DeAll} shows the cross-sectional particle trajectories for a fixed dimensionless curvature radius of $R_c/D = 20$ as the Dean number varies from $De = 2$ to $10$.
The corresponding channel Reynolds numbers $\Rey = De\sqrt{2R_c/D}$ are also indicated in the subcaptions.
At $De = 2$ ($\Rey \approx 12.6$, figure \ref{fig:Traj_Rc0020_DeAll}a), particles converge onto a single stationary point, the VEP, near the inner wall ($\eta^* < 0$).
As $De$ increases, this fixed point transitions into a limit cycle.
With increasing $De$, the periodic orbit shifts from the inner wall region towards the vortex core in the upper half-plane ($\zeta^* > 0$), while maintaining a moderate orbital size up to $De = 10$ ($\Rey \approx 63.2$, figures \ref{fig:Traj_Rc0020_DeAll}b--d).

\begin{figure}
  \centering
  \includegraphics[width=0.85\linewidth]{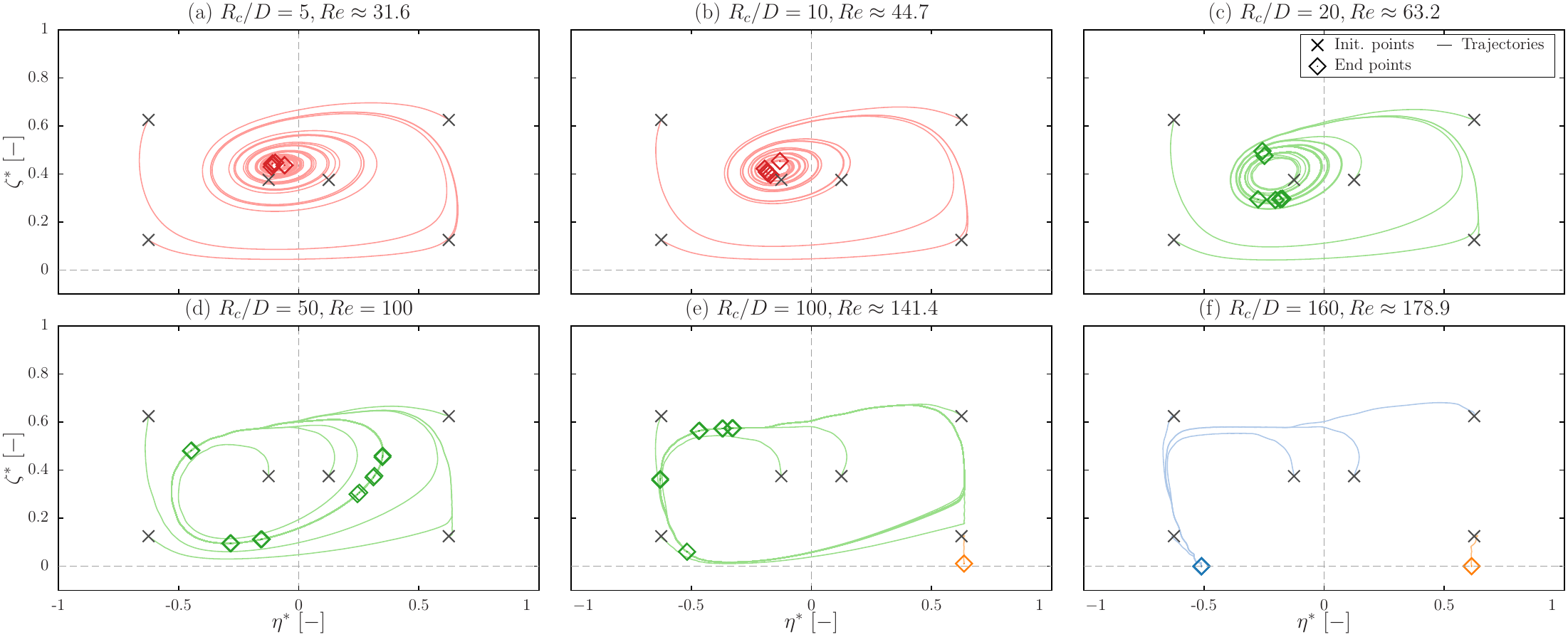}
  \caption{Cross-sectional trajectories of a finite-sized particle ($\varepsilon = 0.2$) for a fixed Dean number $De = 10$ at different dimensionless radii of curvature: (a) $R_c/D = 5$, (b) $R_c/D = 10$, (c) $R_c/D = 20$, (d) $R_c/D = 50$, (e) $R_c/D = 100$, and (f) $R_c/D = 160$. The corresponding Reynolds numbers range from $\Rey \approx 31.6$ to $178.9$. Crosses ($\times$) and diamonds ($\diamond$) denote the initial positions and final converged states, respectively. Colours indicate distinct focusing states: VEP (red), limit cycle (green), Inner MEP (blue), and Outer MEP (orange).}
  \label{fig:Traj_De010_RcALL}
\end{figure}

Figure \ref{fig:Traj_De010_RcALL} presents the cross-sectional particle trajectories for a fixed Dean number of $De = 10$ as the dimensionless curvature radius $R_c/D$ varies from $5$ to $160$.
For a fixed Dean number, increasing $R_c/D$ directly leads to a higher primary axial flow velocity, with the channel Reynolds number rising from $\Rey \approx 31.6$ to $178.9$.
At strong curvatures and relatively low Reynolds numbers ($R_c/D = 5$ and $10$, corresponding to $\Rey \approx 31.6$ and $44.7$), particles spiral inward towards the stationary VEP in the upper half-plane (figures \ref{fig:Traj_De010_RcALL}a,b).
As the curvature is relaxed to $R_c/D = 20$ (figure \ref{fig:Traj_De010_RcALL}c), the VEP transitions into a limit cycle, whose orbital size expands substantially as $R_c/D$ increases further ($R_c/D = 50$, figure \ref{fig:Traj_De010_RcALL}d).
At $R_c/D = 100$ (figure \ref{fig:Traj_De010_RcALL}e), the limit cycle expands to a scale comparable to that of the pSS ring, and the Outer MEP emerges near the outer wall, establishing a bistable state.
Finally, at $R_c/D = 160$ (figure \ref{fig:Traj_De010_RcALL}f), the limit cycle disappears, and particles converge to either the Inner or Outer MEP on the horizontal symmetry plane.
These trajectory patterns demonstrate that even at a fixed Dean number, increasing the primary flow inertia $\Rey$ drives a transition from the VEP, through the limit cycle, to the MEPs.
Combined with the Dean-number dependence at fixed curvature (figure \ref{fig:Traj_Rc0020_DeAll}), these results indicate that neither the curvature radius $R_c/D$ nor the flow inertia ($De$ or $\Rey$) alone is sufficient to uniquely determine the particle focusing behaviour.

\begin{figure}
  \centering
  \includegraphics[width=0.49\linewidth]{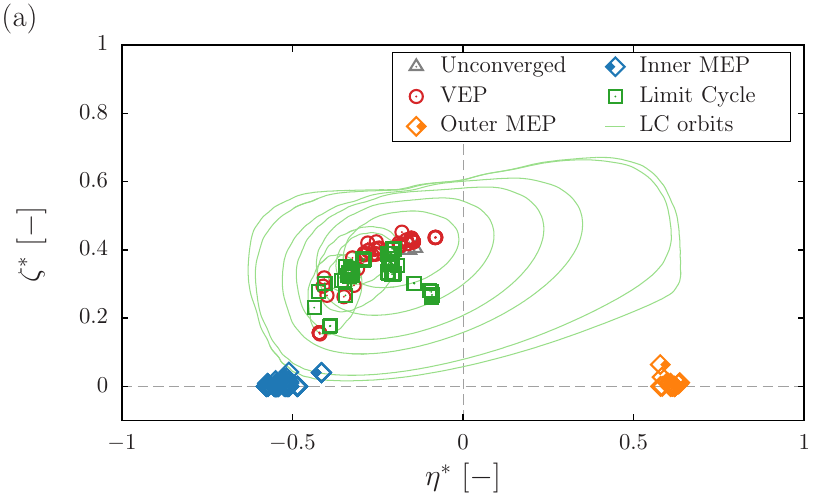}
  \hfill
  \includegraphics[width=0.49\linewidth]{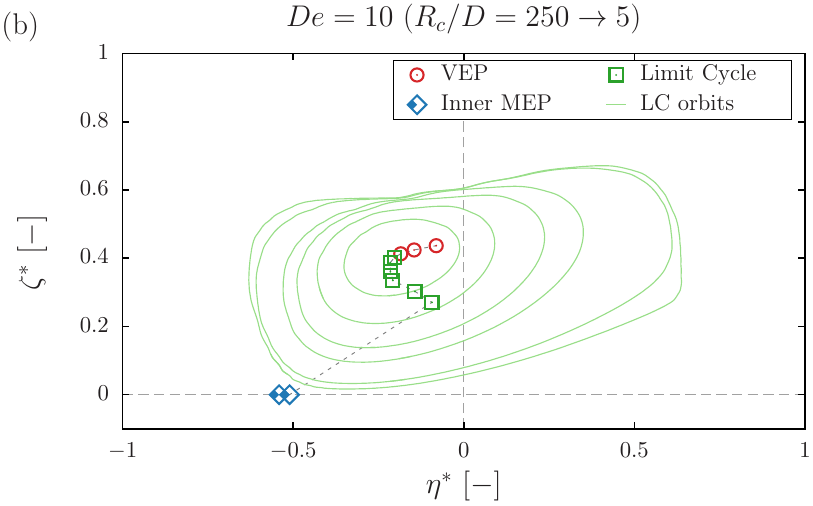}
  \caption{Spatial distribution and continuous progression of the cross-sectional attractors for $\varepsilon = 0.2$: (a) time-averaged focusing positions for all simulated conditions ($R_c/D \in [5, 250]$ and $De \in [2, 10]$), together with the steady closed orbits of the limit cycles (since trajectories from different initial positions converge onto the same closed orbit, a single steady period from one initial position is displayed for each condition), and (b) continuous attractor transition at a fixed Dean number of $De = 10$ as $R_c/D$ decreases from $250$ to $5$, showing the progression from the Inner MEP, through progressively shrinking limit cycle orbits, to the VEP near the Dean vortex core. Symbols and colours indicate distinct focusing patterns: VEP (red circles), limit cycle centres and orbits (green squares and curves), Inner MEP (blue diamonds), Outer MEP (orange diamonds), and unconverged states (grey triangles).}
  \label{fig:ScatterPlot_finalPos}
\end{figure}

To provide an overview of the spatial distribution of the attractors, figure \ref{fig:ScatterPlot_finalPos}(a) plots the time-averaged focusing coordinates for all simulated conditions, together with the steady closed orbits of the limit cycles.
Because trajectories from different initial positions converge onto the same closed orbit for each limit cycle condition, a single steady period from one initial position is displayed for each case.
The VEPs (red circles), the time-averaged centres of the limit cycles (green squares), and the unconverged states (grey triangles) lie along a continuous curve in the upper-inner quadrant ($\eta^* < 0, \zeta^* > 0$), extending from near the inner wall towards the undisturbed Dean vortex centre.
The Inner MEPs (blue diamonds) lie on the horizontal symmetry plane ($\zeta^* = 0$) at the inner-wall end of this curve.
Figure \ref{fig:ScatterPlot_finalPos}(b) highlights this continuous geometric progression at a fixed Dean number of $De = 10$ as the curvature radius decreases from $R_c/D = 250$ to $5$, showing the transition from stationary focusing at the Inner MEP on the horizontal symmetry plane, through progressively shrinking limit cycle orbits, to stationary trapping at the VEP near the Dean vortex core.
In contrast, the Outer MEPs (orange diamonds in figure \ref{fig:ScatterPlot_finalPos}a) form an isolated cluster near the outer wall on the horizontal symmetry plane.
Comparing the radial locations of the Inner and Outer MEPs reveals a clear asymmetry with respect to the vertical centreline ($\eta^* = 0$), in contrast to the symmetric MEPs in a straight square duct, reflecting the outward push of the secondary Dean drag along the horizontal symmetry plane.

\subsubsection{Bifurcation structure and comparison with the asymptotic theory}
\label{sssec:bifurcation_compare_ha2022}
To assess the influence of finite particle size and finite inertia ($\Rey, De$), we now examine the bifurcation structure in terms of dimensionless scaling parameters.

As noted in \S \ref{ssec:compare_small_particle}, \citet{ha2022dynamics} proposed the geometric parameter $\kappa = 2D^4/(d^3 R_c) = 2\lambda/\varepsilon^3$ to measure the relative magnitude of the Dean drag to the inertial lift force, demonstrating that in the asymptotic limit ($\varepsilon \ll 1, \Rey_p \ll 1$) the focusing state is uniquely determined by $\kappa$.
For the fixed blockage ratio $\varepsilon = 0.2$ considered here, this parameter reduces to $\kappa = 250/(R_c/D)$, which depends solely on the dimensionless curvature radius.

\begin{figure}
  \centering
  \includegraphics[width=\linewidth]{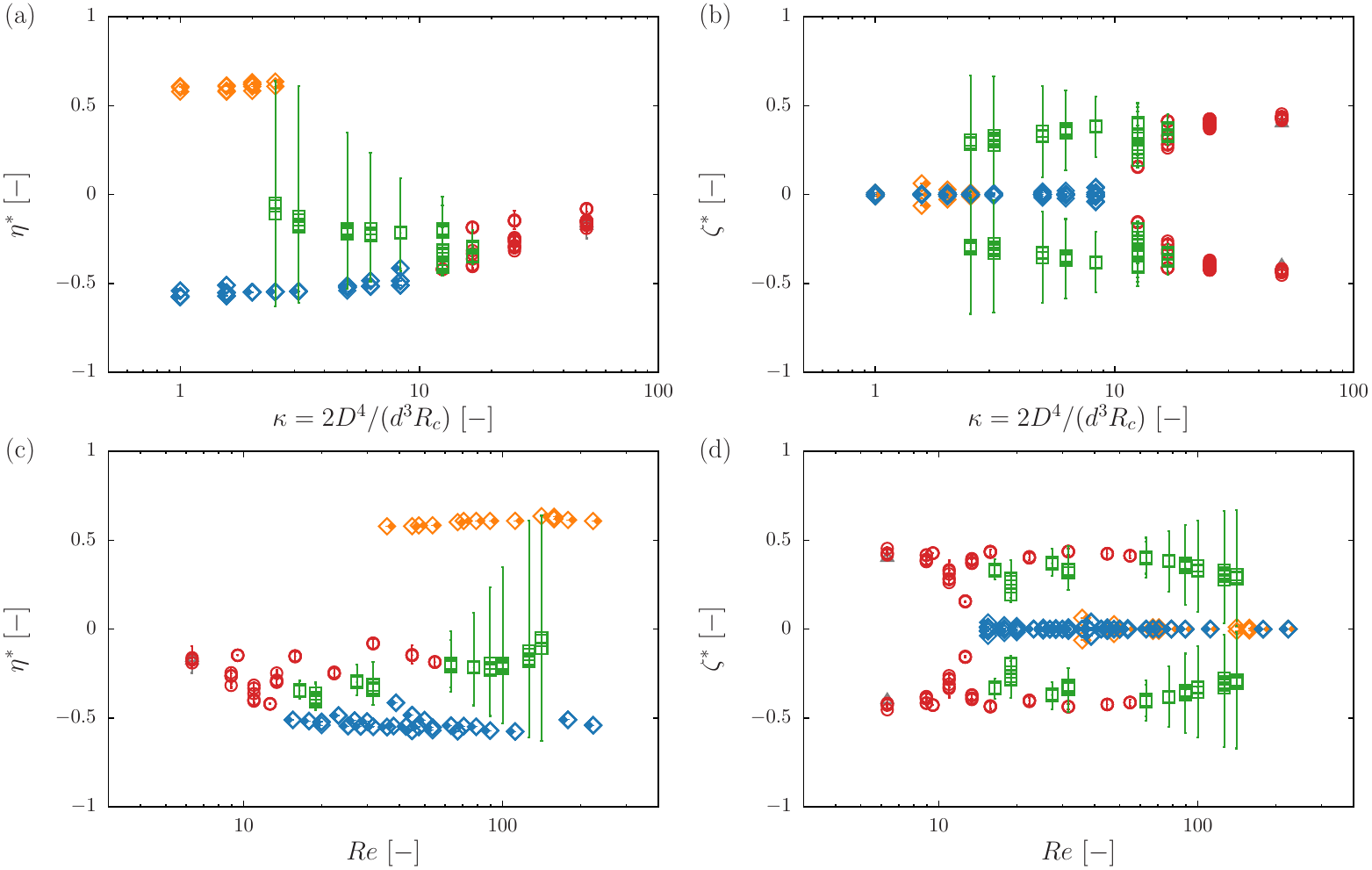}
  \caption{Bifurcation diagrams of the focusing patterns for a finite-sized particle ($\varepsilon = 0.2$). The upper panels (a,b) and lower panels (c,d) show the dependence of the cross-sectional focusing coordinates $(\eta^*, \zeta^*)$ on the dimensionless curvature parameter $\kappa = 2D^4/(d^3 R_c)$ and the channel Reynolds number $\Rey$, respectively. Symbols represent distinct focusing states: VEP (red circles), limit cycle (green squares), Inner MEP (blue diamonds), and Outer MEP (orange diamonds). For periodic orbits, time-averaged coordinates are plotted as symbols, with their spatial oscillation ranges indicated by asymmetric error bars.}
  \label{fig:bifurcation_kappa_Re}
\end{figure}

Figure \ref{fig:bifurcation_kappa_Re} presents the final focusing positions across all simulated flow conditions as bifurcation diagrams plotted against the geometric parameter $\kappa$ (figures \ref{fig:bifurcation_kappa_Re}a,b) and the channel Reynolds number $\Rey$ (figures \ref{fig:bifurcation_kappa_Re}c,d).
For periodic orbits, symbols indicate the time-averaged coordinates, and asymmetric error bars denote the oscillation ranges between the minimum and maximum values.

As shown in figures \ref{fig:bifurcation_kappa_Re}(a,b), multiple distinct focusing states occur at the same value of $\kappa$.
This demonstrates that the single-parameter bifurcation predicted by the asymptotic theory \citep{ha2022dynamics} does not hold for finite-sized particles.
Although $\kappa$ alone cannot uniquely determine the focusing state, the attractors still follow an orderly and continuous progression with increasing $\kappa$.
In the radial coordinate $\eta^*$ (figure \ref{fig:bifurcation_kappa_Re}a), beyond the low-$\kappa$ regime dominated by the Inner and Outer MEPs ($\kappa \lesssim 2$), the limit cycle first emerges at $\kappa = 2.5$, with its horizontal oscillation spanning the distance between the two MEPs.
As $\kappa$ increases further, the orbital amplitude progressively narrows as the orbit converges into the stationary VEP.
Similarly, in the vertical coordinate $\zeta^*$ (figure \ref{fig:bifurcation_kappa_Re}b), the vertical oscillation shrinks with increasing $\kappa$, converging towards the symmetric VEPs at $\zeta^* \approx \pm 0.4$.

These observed transitions fundamentally differ from the predictions of the asymptotic theory.
In the asymptotic theory, the system exhibits four-point MEPs in the inertia-dominated regime ($\kappa \lesssim 10$), a single Inner MEP in the intermediate regime ($10 \lesssim \kappa \lesssim 25$), and a periodic limit cycle in the vortex-dominated regime ($\kappa \gtrsim 25$).
In contrast, the present DNS for $\varepsilon = 0.2$ yields unique or bistable Inner/Outer MEPs (without Top/Bottom MEPs) for $\kappa \lesssim 2.5$, an overlap of Inner MEPs, limit cycles, and VEPs over $2.5 \le \kappa < 25$, and focusing exclusively at the VEP for $\kappa \ge 25$.
A similar limitation applies to the scaling parameter $R_f = a^2 R_c / D^3$ proposed by \citet{DiCarlo2009inertial}, where $a = d/2$ denotes the particle radius.
For $\varepsilon = 0.2$, this parameter simplifies to $R_f = 2.5 \kappa^{-1}$ and therefore cannot capture transitions across different flow rates.

\begin{figure}
  \centering
  \includegraphics[width=\linewidth]{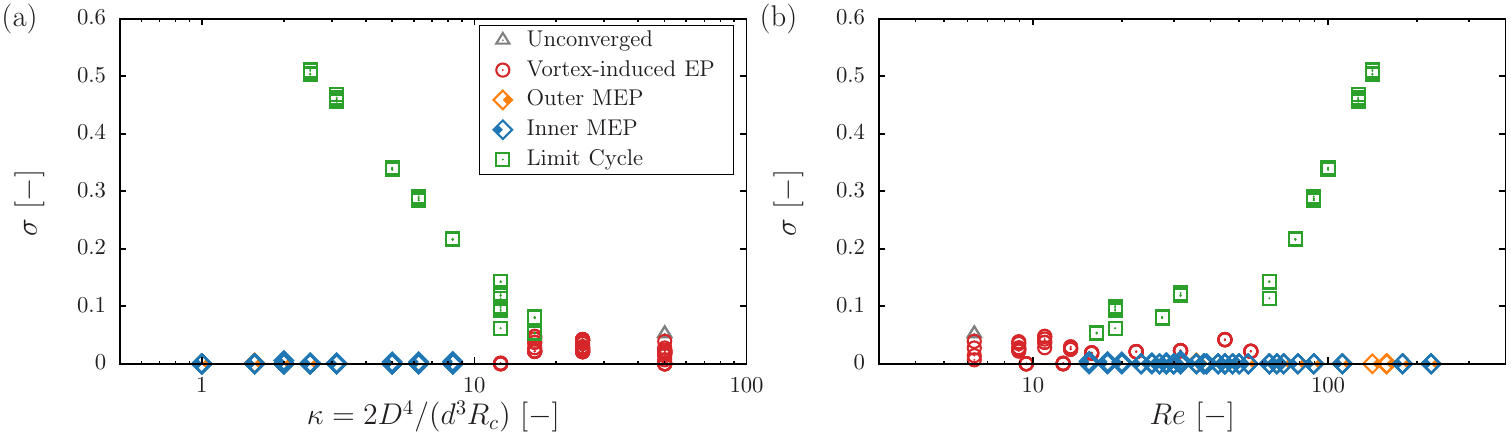}
  \caption{Orbital fluctuation amplitude $\sigma$ of the finite-sized particle ($\varepsilon = 0.2$) across all computational cases, plotted against (a) the curvature parameter $\kappa$ and (b) the channel Reynolds number $\Rey$. Outside the limit cycle regime ($\sigma > 0$), stationary focusing states (VEP and MEPs) correspond to $\sigma = 0$.}
  \label{fig:orbital_fluctuation_sigma}
\end{figure}

The effect of the flow rate is examined in figures \ref{fig:bifurcation_kappa_Re}(c,d) by plotting the focusing coordinates against the channel Reynolds number $\Rey$.
Even in terms of $\Rey$, the focusing states are not uniquely separated, as MEPs, limit cycles, and the VEP all appear across $\Rey \approx 20\text{--}180$.
As quantified by the orbital fluctuation amplitude $\sigma$ \eqref{eq:def_sigma} in figure \ref{fig:orbital_fluctuation_sigma}, the limit cycles ($\sigma > 0$) emerge within $2.5 \le \kappa \le 25$ (figure \ref{fig:orbital_fluctuation_sigma}a), and their amplitude increases gradually over $\Rey \approx 20\text{--}80$ before rising steeply for $\Rey \gtrsim 80$ (figure \ref{fig:orbital_fluctuation_sigma}b).

Thus, while $\kappa$ and $\Rey$ each capture partial trends of the attractor progression and orbital growth, neither parameter alone can uniquely determine the focusing state of finite-sized particles.
The hydrodynamic mechanisms underlying this breakdown of $\kappa$-based scaling are examined in \S \ref{sec:discussion}.

\section{Discussion}
\label{sec:discussion}
As shown in \S \ref{sec:results}, the focusing behaviour of finite-sized particles ($\varepsilon = 0.2$) differs qualitatively from the predictions of small-particle asymptotic theories \citep{Harding_Stokes_Bertozzi_2019, ha2022dynamics}, with distinct focusing states occurring at identical values of $\kappa$ depending on $De$.
Moreover, figure \ref{fig:ScatterPlot_finalPos} demonstrates that the vortex-trapped states (limit cycles and the stationary VEP) evolve continuously from the Inner MEP on the horizontal symmetry plane, with this transition shifting to progressively smaller $\kappa$ as $De$ increases.
This continuous progression suggests that the transition to vortex-trapped states is initiated by the loss of stability of the Inner MEP.
To examine this mechanism and clarify the breakdown of $\kappa$-based scaling, we perform additional constrained-particle DNS in both straight and curved square ducts.

The discussion is organised as follows.
In \S \ref{sec:stability_framework}, we formulate the linear stability criteria about the Inner MEP, outline the force directions near the horizontal symmetry plane, and introduce a force decomposition separating straight-duct inertial lift, point-particle Stokes Dean drag, and a curved-duct residual force.
In \S \ref{sec:step1_superposition}, we evaluate the $\Rey$-dependence of the straight-duct inertial lift via constrained-particle DNS and test to what extent linear superposition predicts the free-particle transition.
Finally, in \S \ref{sec:step2_outliers_verification}, we directly evaluate the radial and vertical components of the curved-duct residual force near the Inner MEP using curved-duct constrained-particle DNS to clarify their role in Inner MEP stability.

\subsection{Cross-sectional force balance and static stability framework}
\label{sec:stability_framework}

\subsubsection{Linear stability criteria about the Inner MEP}
\label{sssec:linear_stability_criteria}
Consider a rigid sphere of diameter $d$ held at a fixed cross-sectional position $(\eta^*, \zeta^*)$ with $\boldsymbol{v}_p^\perp = \boldsymbol{0}$, while translating freely in the streamwise direction and rotating freely about all three axes.
We denote the resulting cross-sectional hydrodynamic force acting on the sphere by $\boldsymbol{F}^\perp(\eta^*, \zeta^*) = (F_\eta, F_\zeta)$.

By symmetry about $\zeta^* = 0$, $F_\eta$ is even in $\zeta^*$ whereas $F_\zeta$ is odd in $\zeta^*$.
Along the horizontal symmetry plane ($\zeta^* = 0$), the vertical force and cross-derivatives therefore vanish identically,
\begin{equation}
  F_\zeta(\eta^*, 0) = 0, \qquad
  \left.\frac{\partial F_\eta}{\partial \zeta^*}\right|_{\zeta^* = 0} = 0, \qquad
  \left.\frac{\partial F_\zeta}{\partial \eta^*}\right|_{\zeta^* = 0} = 0.
  \label{eq:symmetry_cross_derivatives}
\end{equation}
For an infinitesimal displacement $(\Delta\eta^*, \Delta\zeta^*)$ from an Inner MEP $(\eta_{\mathrm{eq}}^*, 0)$ satisfying $F_\eta(\eta_{\mathrm{eq}}^*, 0) = 0$, expanding $\boldsymbol{F}^\perp$ to first order yields decoupled radial and vertical force perturbations,
\begin{equation}
  \delta F_\eta = \left.\frac{\partial F_\eta}{\partial \eta^*}\right|_{(\eta_{\mathrm{eq}}^*, 0)} \Delta\eta^*, \qquad
  \delta F_\zeta = \left.\frac{\partial F_\zeta}{\partial \zeta^*}\right|_{(\eta_{\mathrm{eq}}^*, 0)} \Delta\zeta^*.
  \label{eq:linearised_restoring_force}
\end{equation}

Linear stability of the Inner MEP requires both force gradients to be negative, namely $\left.\partial F_\eta/\partial \eta^*\right|_{(\eta_{\mathrm{eq}}^*, 0)} < 0$ and $\left.\partial F_\zeta/\partial \zeta^*\right|_{(\eta_{\mathrm{eq}}^*, 0)} < 0$.

\subsubsection{Force directions near the horizontal symmetry plane}
\label{sssec:force_directions_schematic}
\begin{figure}
  \centering
  \includegraphics[width=\linewidth]{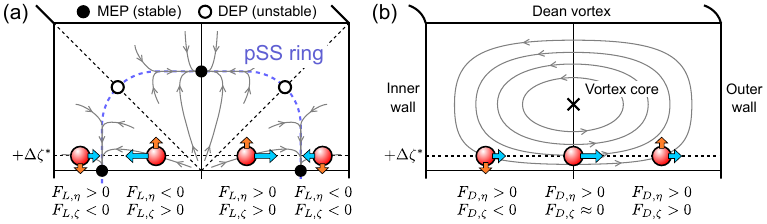}
  \caption{Schematic of the cross-sectional force directions at a small vertical displacement $\zeta^* = +\Delta\zeta^*$ in the upper half of the square duct: (a) straight-duct inertial lift $\boldsymbol{F}_L^{\mathrm{straight}}$ together with the pSS ring (dashed curve), stable MEPs (filled circles), unstable DEPs (open circles), and representative migration trajectories (grey arrows), dividing the near-midline region into four sign zones, and (b) secondary Dean drag $\boldsymbol{F}_D$ together with the upper Dean vortex streamlines (grey arrows) and vortex core ($\times$). Cyan and orange arrows indicate the radial ($\eta$) and vertical ($\zeta$) force components, respectively.}
  \label{fig:schematic_lift_dean_drag}
\end{figure}

Before quantifying the individual force contributions, it is helpful to classify the qualitative directions of the straight-duct inertial lift $\boldsymbol{F}_L^{\mathrm{straight}}$ and the secondary Dean drag $\boldsymbol{F}_D$ for a small positive vertical displacement $\zeta^* = +\Delta\zeta^*$ near the horizontal symmetry plane (figure \ref{fig:schematic_lift_dean_drag}).

For the straight-duct inertial lift (figure \ref{fig:schematic_lift_dean_drag}a), the region near $\zeta^* = +\Delta\zeta^*$ broadly divides into four zones according to whether the particle lies inside or outside the pSS ring and whether $\eta^*$ is negative or positive \citep{Hood_Lee_Roper_2015, Shichi2017_pSSring}.
In the inner half ($\eta^* < 0$), outside the pSS ring near the inner wall, wall repulsion acts outward ($F_{L,\eta}^{\mathrm{straight}} > 0$) while the vertical lift restores the particle towards the symmetry plane ($F_{L,\zeta}^{\mathrm{straight}} < 0$).
Inside the pSS ring, the shear-gradient lift acts inward ($F_{L,\eta}^{\mathrm{straight}} < 0$), whereas the vertical lift reverses to push the particle away from $\zeta^* = 0$ towards the top wall ($F_{L,\zeta}^{\mathrm{straight}} > 0$).
By left--right symmetry of the straight square duct, the outer half ($\eta^* > 0$) exhibits the opposite sign of $F_{L,\eta}^{\mathrm{straight}}$ and the same sign pattern of $F_{L,\zeta}^{\mathrm{straight}}$, namely $(F_{L,\eta}^{\mathrm{straight}} > 0, F_{L,\zeta}^{\mathrm{straight}} > 0)$ inside the pSS ring and $(F_{L,\eta}^{\mathrm{straight}} < 0, F_{L,\zeta}^{\mathrm{straight}} < 0)$ outside the pSS ring.

For the secondary Dean drag near $\zeta^* = +\Delta\zeta^*$ (figure \ref{fig:schematic_lift_dean_drag}b), excluding the immediate vicinity of the walls where weak secondary circulations may occur, the radial component is directed outward ($F_{D,\eta} > 0$) across the cross section.
In the inner half ($\eta^* < 0$), the returning secondary flow converges towards $\zeta^* = 0$ as it accelerates outward, so that $F_{D,\zeta} < 0$ acts as a stabilising restoring force towards the symmetry plane.
Near the vertical centreline ($\eta^* \approx 0$), the secondary flow runs nearly parallel to the symmetry plane ($F_{D,\zeta} \approx 0$), whereas in the outer half ($\eta^* > 0$) it diverges away from $\zeta^* = 0$ towards the top wall, so that $F_{D,\zeta} > 0$ acts in the destabilising direction.
Consequently, near the Inner MEP ($\eta^* < 0$), radial equilibrium is governed by the competition between the inward inertial lift ($F_{L,\eta}^{\mathrm{straight}} < 0$) and the outward Dean drag ($F_{D,\eta} > 0$), while vertical stability is governed by the competition between the stabilising vertical Dean drag ($F_{D,\zeta} < 0$) and the straight-duct vertical lift ($F_{L,\zeta}^{\mathrm{straight}}$), which turns destabilising once the particle is pushed inside the pSS ring.

\subsubsection{Force decomposition and non-dimensionalisation}
\label{sssec:force_decomposition}
To quantify the competing contributions illustrated above, we decompose the cross-sectional force $\boldsymbol{F}^\perp(\eta^*, \zeta^*)$ into three parts,
\begin{equation}
  \boldsymbol{F}^\perp(\eta^*, \zeta^*) = \boldsymbol{F}_L^{\mathrm{straight}}(\eta^*, \zeta^*) + \boldsymbol{F}_D^{\mathrm{Stokes}}(\eta^*, \zeta^*) + \boldsymbol{F}_{\mathrm{res}}^\perp(\eta^*, \zeta^*).
  \label{eq:exact_force_decomposition}
\end{equation}
Here, $\boldsymbol{F}_L^{\mathrm{straight}}(\eta^*, \zeta^*)$ is the inertial lift acting on the same finite-sized sphere ($\varepsilon = 0.2$) at the same position $(\eta^*, \zeta^*)$ and Reynolds number $\Rey$ in a straight square duct ($\lambda = 0$), and $\boldsymbol{F}_D^{\mathrm{Stokes}}(\eta^*, \zeta^*) \equiv 3\pi\mu d \, \boldsymbol{u}_{\mathrm{PF}}^\perp(\eta^*, \zeta^*)$ is the point-particle Stokes drag evaluated from the undisturbed secondary Dean velocity $\boldsymbol{u}_{\mathrm{PF}}^\perp = (u_{\mathrm{PF},\eta}, u_{\mathrm{PF},\zeta})$ at the particle centre.
The residual force $\boldsymbol{F}_{\mathrm{res}}^\perp(\eta^*, \zeta^*)$ is defined as the difference between $\boldsymbol{F}^\perp$ and the sum of these two terms, including all remaining finite-size, wall-confinement, and finite-$\Rey$ curvature effects.

Normalising forces by the characteristic inertial lift scale $\rho U^2 d^4 / D^2$ gives the dimensionless force coefficients $\boldsymbol{C}^\perp$, $\boldsymbol{C}_L^{\mathrm{straight}}$, $\boldsymbol{C}_D^{\mathrm{Stokes}}$, and $\boldsymbol{C}_{\mathrm{res}}^\perp$.
As established in \S \ref{ssec:undisturbed_flow} (figure \ref{fig:sec24_vortex_core_and_Uperp_vs_De}b), across $De \in [2, 10]$ the undisturbed secondary velocity obeys the self-similar scaling
\begin{equation}
  \boldsymbol{u}_{\mathrm{PF}}^\perp(\eta^*, \zeta^*) = \frac{\nu}{D} De^2 \, \hat{\boldsymbol{u}}^\perp(\eta^*, \zeta^*) = \frac{\lambda}{2} \Rey \, U \, \hat{\boldsymbol{u}}^\perp(\eta^*, \zeta^*),
  \label{eq:weak_dean_self_similar}
\end{equation}
with a universal dimensionless profile $\hat{\boldsymbol{u}}^\perp = (\hat{u}_\eta^\perp, \hat{u}_\zeta^\perp)$.
Under this normalisation, the point-particle Stokes Dean drag coefficient takes the compact form
\begin{equation}
  \boldsymbol{C}_D^{\mathrm{Stokes}}(\eta^*, \zeta^*) = \frac{3\pi}{4} \kappa \, \hat{\boldsymbol{u}}^\perp(\eta^*, \zeta^*),
  \label{eq:nondim_stokes_drag}
\end{equation}
where $\kappa = 2\lambda/\varepsilon^3 = 2 D^4/(d^3 R_c)$ emerges naturally.
Using \eqref{eq:exact_force_decomposition} and \eqref{eq:nondim_stokes_drag}, the dimensionless radial force and the linear stability gradients in \eqref{eq:linearised_restoring_force} along $\zeta^* = 0$ are expressed as
\begin{align}
  C_\eta(\eta^*, 0) &= C_{L,\eta}^{\mathrm{straight}}(\eta^*, 0) + \frac{3\pi}{4} \kappa \, \hat{u}_\eta^\perp(\eta^*, 0) + C_{\mathrm{res},\eta}^\perp(\eta^*, 0), \label{eq:nondim_C_eta} \\
  \left.\frac{\partial C_\eta}{\partial \eta^*}\right|_{\zeta^* = 0} &= \left.\frac{\partial C_{L,\eta}^{\mathrm{straight}}}{\partial \eta^*}\right|_{\zeta^* = 0} + \frac{3\pi}{4} \kappa \left.\frac{\partial \hat{u}_\eta^\perp}{\partial \eta^*}\right|_{\zeta^* = 0} + \left.\frac{\partial C_{\mathrm{res},\eta}^\perp}{\partial \eta^*}\right|_{\zeta^* = 0}, \label{eq:nondim_dC_eta} \\
  \left.\frac{\partial C_\zeta}{\partial \zeta^*}\right|_{\zeta^* = 0} &= \left.\frac{\partial C_{L,\zeta}^{\mathrm{straight}}}{\partial \zeta^*}\right|_{\zeta^* = 0} + \frac{3\pi}{4} \kappa \left.\frac{\partial \hat{u}_\zeta^\perp}{\partial \zeta^*}\right|_{\zeta^* = 0} + \left.\frac{\partial C_{\mathrm{res},\zeta}^\perp}{\partial \zeta^*}\right|_{\zeta^* = 0}. \label{eq:nondim_dC_zeta}
\end{align}
Here, the Inner MEP position $\eta_{\mathrm{eq}}^*$ is determined by the radial equilibrium condition $C_\eta(\eta_{\mathrm{eq}}^*, 0) = 0$ in \eqref{eq:nondim_C_eta}, whereas its radial and vertical linear stability require $\partial C_\eta/\partial \eta^*|_{(\eta_{\mathrm{eq}}^*, 0)} < 0$ in \eqref{eq:nondim_dC_eta} and $\partial C_\zeta/\partial \zeta^*|_{(\eta_{\mathrm{eq}}^*, 0)} < 0$ in \eqref{eq:nondim_dC_zeta}, respectively.
In the asymptotic limit where $\boldsymbol{C}_{\mathrm{res}}^\perp = \boldsymbol{0}$ and $\boldsymbol{C}_L^{\mathrm{straight}}$ is independent of $\Rey$, \eqref{eq:nondim_C_eta}--\eqref{eq:nondim_dC_zeta} depend solely on $\kappa$, recovering the single-parameter description of \citet{ha2022dynamics}.

For a finite-sized particle ($\varepsilon = 0.2$) at moderate inertia ($\Rey_p \lesssim 9$ in the present study), both the $\Rey$-dependence of $\boldsymbol{C}_L^{\mathrm{straight}}$ and a non-zero residual force $\boldsymbol{C}_{\mathrm{res}}^\perp$ can break this $\kappa$-only scaling.
In the following, we first neglect $\boldsymbol{C}_{\mathrm{res}}^\perp$ and examine to what extent the superposition of $\boldsymbol{C}_L^{\mathrm{straight}}$ and $\boldsymbol{C}_D^{\mathrm{Stokes}}$ accounts for the observed transitions.

\subsection{Linear superposition of straight-duct lift and Stokes Dean drag}
\label{sec:step1_superposition}

\subsubsection{Reynolds-number dependence of the straight-duct inertial lift}
\label{sssec:straight_duct_CL_Re}
In straight channels and square ducts, previous theoretical, experimental, and numerical studies have established that the inertial lift coefficient $\boldsymbol{C}_L^{\mathrm{straight}}$ varies substantially with the Reynolds number \citep{Asmolov1999, Matas2004, DiCarlo2009Particle, Miura2014inertial, Nakagawa2015}.
To evaluate the straight-duct quantities entering \eqref{eq:nondim_C_eta}--\eqref{eq:nondim_dC_zeta} across the Reynolds number range of our curved-duct simulations ($\Rey \in [6.3, 223.6]$), we performed constrained-particle DNS in a straight square duct for $\varepsilon = 0.2$ at 14 Reynolds numbers spanning $\Rey \in [10, 225]$, fixing the sphere at $|\eta^*| = 0\text{--}0.75$ in increments of $0.0625$ and $\zeta^* \in \{0, 0.0625, 0.125\}$.
Values at intermediate Reynolds numbers are obtained by interpolation across this dataset.

\begin{figure}
  \centering
  \includegraphics[width=\linewidth]{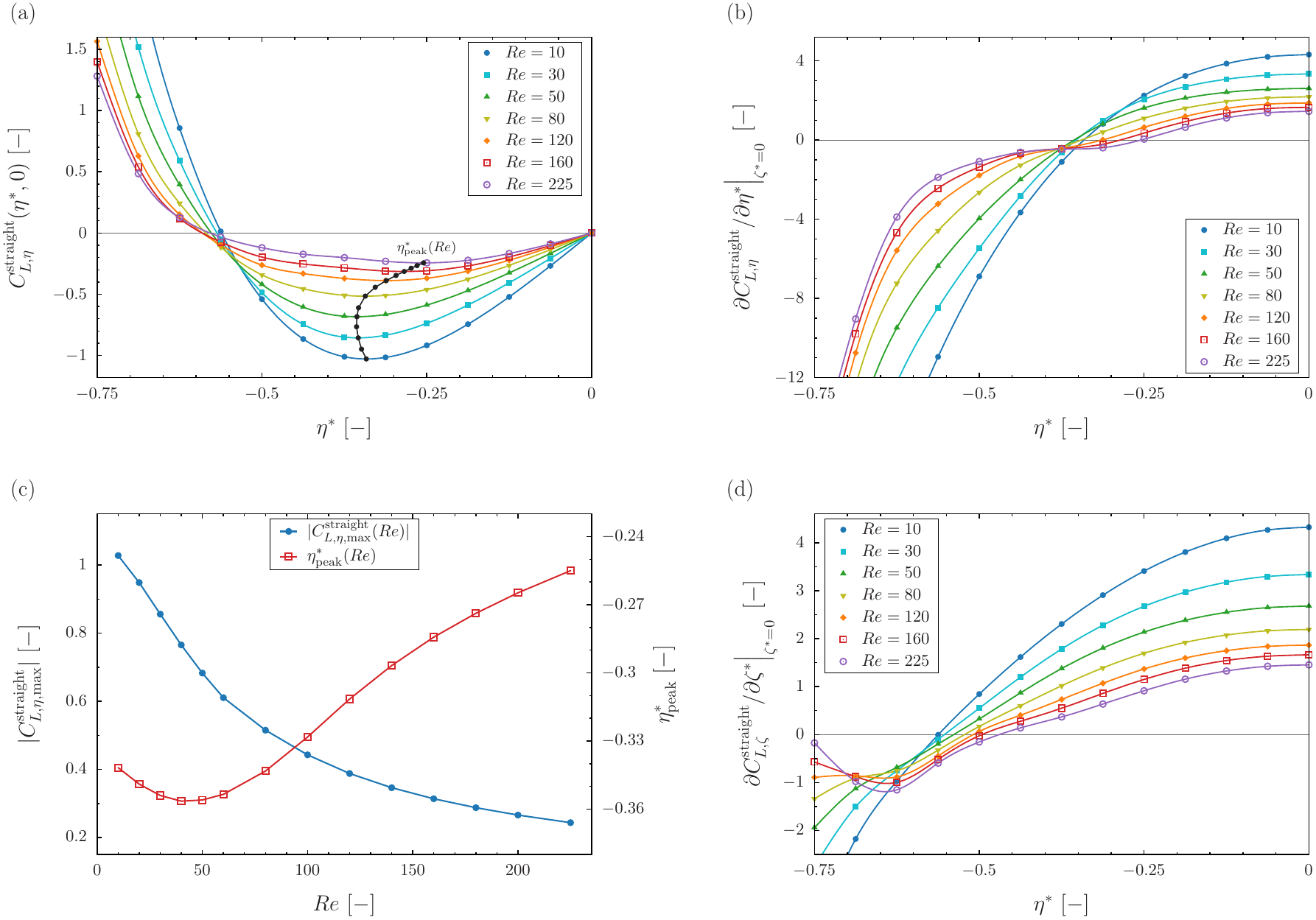}
  \caption{Reynolds-number dependence of the straight-duct inertial lift for $\varepsilon = 0.2$ along the horizontal symmetry plane ($\zeta^* = 0$) obtained from constrained-particle DNS: (a) radial lift coefficient $C_{L,\eta}^{\mathrm{straight}}(\eta^*, 0)$ for representative Reynolds numbers ($\Rey = 10, 30, 50, 80, 120, 160,$ and $225$), with black circles tracing the locus of the lift peak $\eta_{\mathrm{peak}}^*(\Rey)$, (b) radial lift gradient $\partial C_{L,\eta}^{\mathrm{straight}}/\partial \eta^*|_{\zeta^* = 0}$ for the same representative Reynolds numbers, (c) peak inward lift magnitude $|C_{L,\eta,\max}^{\mathrm{straight}}(\Rey)|$ (left axis, blue circles) and peak coordinate $\eta_{\mathrm{peak}}^*(\Rey)$ (right axis, red open squares) across all 14 Reynolds numbers ($\Rey \in [10, 225]$), and (d) vertical lift gradient $\partial C_{L,\zeta}^{\mathrm{straight}}/\partial \zeta^*|_{\zeta^* = 0}$ for the same representative Reynolds numbers.}
  \label{fig:straight_CL_Re_3panel}
\end{figure}

Figure \ref{fig:straight_CL_Re_3panel} presents the straight-duct inertial lift and its spatial gradients along $\zeta^* = 0$, showing that both the magnitude and profile of the lift depend strongly on $\Rey$.
In figure \ref{fig:straight_CL_Re_3panel}(a), the inertial lift $C_{L,\eta}^{\mathrm{straight}}(\eta^*, 0)$ decays with increasing $\Rey$, and its peak position $\eta_{\mathrm{peak}}^*(\Rey)$ shifts towards the duct centre.
Correspondingly, figure \ref{fig:straight_CL_Re_3panel}(b) shows that the radial lift gradient $\partial C_{L,\eta}^{\mathrm{straight}}/\partial \eta^*|_{\zeta^* = 0}$ is negative near the inner wall and turns positive beyond the lift peak $\eta_{\mathrm{peak}}^*(\Rey)$, marking the limit of radial stability.
Figure \ref{fig:straight_CL_Re_3panel}(c) shows that $|C_{L,\eta,\max}^{\mathrm{straight}}(\Rey)|$ decreases monotonically with $\Rey$, whereas $\eta_{\mathrm{peak}}^*(\Rey)$ shifts towards the duct centre for $\Rey \gtrsim 40$.
Figure \ref{fig:straight_CL_Re_3panel}(d) shows the vertical lift gradient $\partial C_{L,\zeta}^{\mathrm{straight}}/\partial \zeta^*|_{\zeta^* = 0}$, which governs vertical stability.
Consistent with \S \ref{sssec:force_directions_schematic}, the straight-duct lift acts in the destabilising direction ($\partial C_{L,\zeta}^{\mathrm{straight}}/\partial \zeta^*|_{\zeta^* = 0} > 0$) over most of the interior inside the pSS ring ($-0.55 \lesssim \eta^* \le 0$, depending on $\Rey$), and its magnitude also decreases with increasing $\Rey$.

\subsubsection{Linear stability prediction under superposition}
\label{sssec:step1_stability_verification}
\begin{figure}
  \centering
  \includegraphics[width=\linewidth]{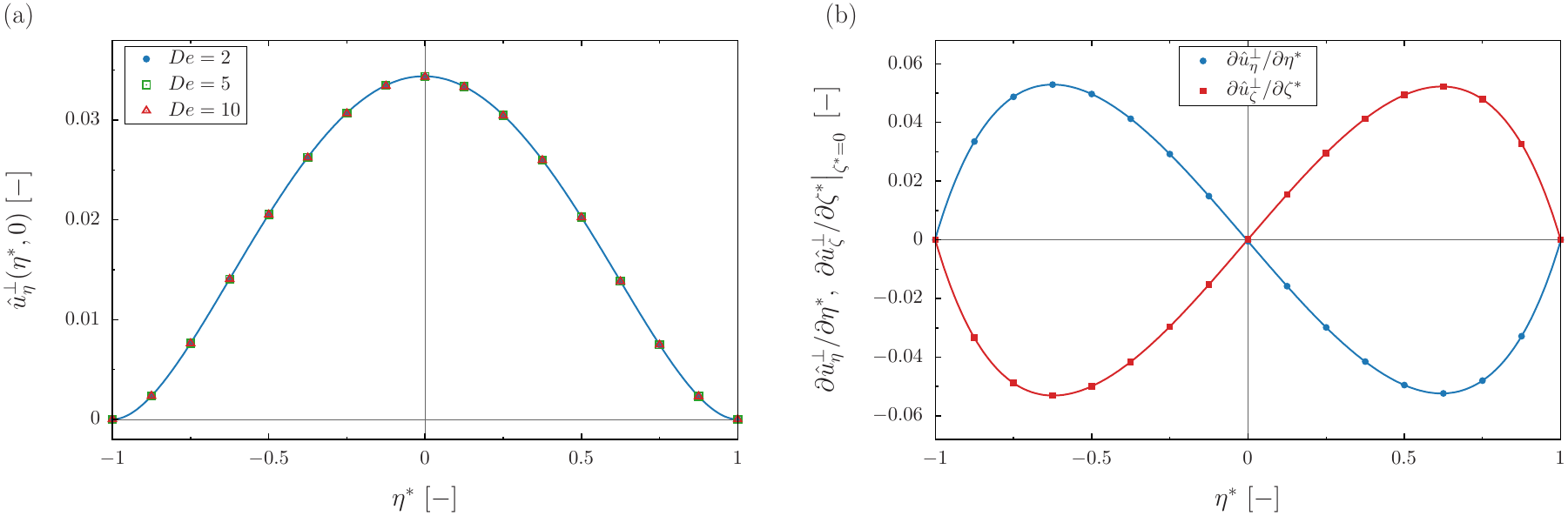}
  \caption{Universal dimensionless secondary velocity and velocity gradients of the undisturbed curved-duct flow along the horizontal symmetry plane ($\zeta^* = 0$) for $R_c/D = 50$: (a) radial secondary velocity $\hat{u}_\eta^\perp(\eta^*, 0)$ at $De = 2, 5,$ and $10$, collapsing onto a single profile, and (b) radial and vertical velocity gradients $\partial \hat{u}_\eta^\perp/\partial \eta^*|_{\zeta^* = 0}$ (blue circles) and $\partial \hat{u}_\zeta^\perp/\partial \zeta^*|_{\zeta^* = 0}$ (red squares).}
  \label{fig:Dean_uhat_profile_2panel}
\end{figure}

Before evaluating \eqref{eq:nondim_C_eta}--\eqref{eq:nondim_dC_zeta} under linear superposition ($\boldsymbol{C}_{\mathrm{res}}^\perp = \boldsymbol{0}$), we examine the dimensionless secondary velocity $\hat{u}_\eta^\perp(\eta^*, 0)$ and its spatial gradients entering the Stokes Dean drag term (figure \ref{fig:Dean_uhat_profile_2panel}).
In figure \ref{fig:Dean_uhat_profile_2panel}(a), the profiles for $De = 2, 5,$ and $10$ collapse onto a single curve that increases monotonically from zero at the inner wall ($\eta^* = -1$) to a maximum at the duct centre ($\eta^* = 0$).
In figure \ref{fig:Dean_uhat_profile_2panel}(b), the radial and vertical gradients are antisymmetric about $\eta^* = 0$, with $\partial \hat{u}_\eta^\perp/\partial \eta^*|_{\zeta^* = 0} > 0$ and $\partial \hat{u}_\zeta^\perp/\partial \zeta^*|_{\zeta^* = 0} < 0$ throughout the inner half ($\eta^* < 0$), reflecting the vertical convergence of the secondary flow towards $\zeta^* = 0$.

\begin{figure}
  \centering
  \includegraphics[width=\linewidth]{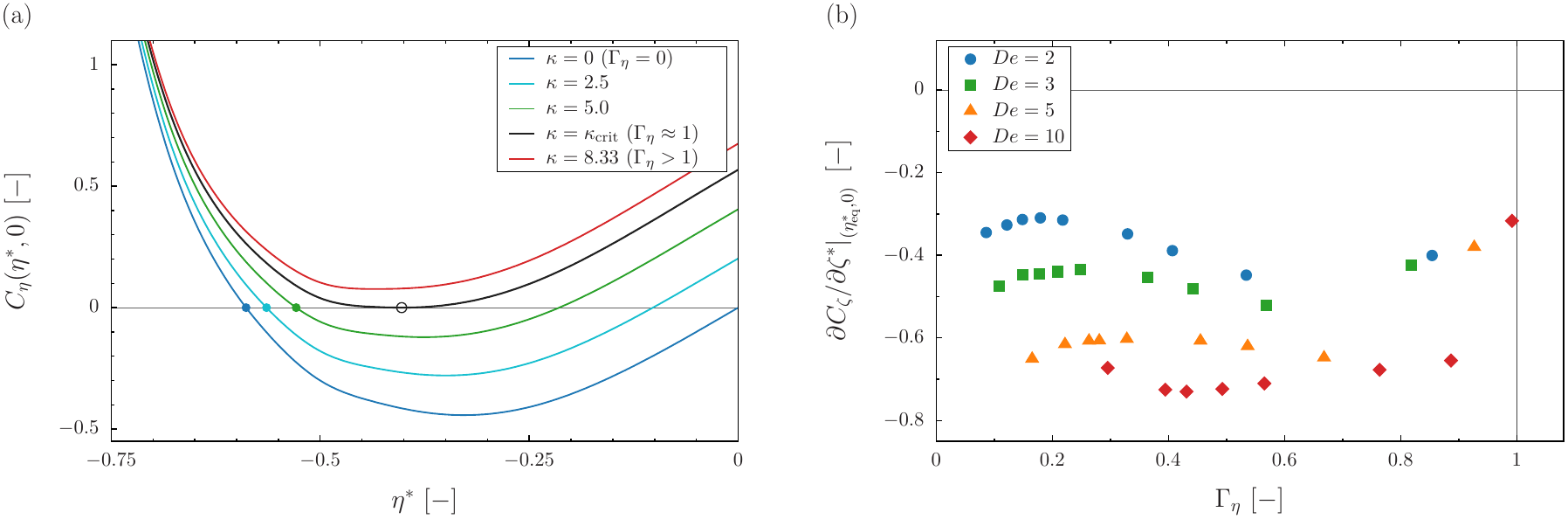}
  \caption{Radial and vertical stability of the Inner MEP predicted by linear superposition ($\boldsymbol{C}_{\mathrm{res}}^\perp = \boldsymbol{0}$): (a) radial force profile $C_\eta(\eta^*, 0)$ at $\Rey = 100$ for increasing $\kappa$, where filled circles denote stable horizontal equilibria $\eta_{\mathrm{eq}}^*$ and the open circle marks the saddle-node bifurcation at $\kappa = \kappa_{\mathrm{crit}}$ ($\Gamma_\eta \approx 1$), and (b) net vertical force gradient $\partial C_\zeta/\partial \zeta^*|_{(\eta_{\mathrm{eq}}^*, 0)}$ evaluated at the horizontal equilibrium predicted by linear superposition across all conditions with $\Gamma_\eta < 1$ for $De = 2, 3, 5,$ and $10$.}
  \label{fig:superposition_stability_2panel}
\end{figure}

We now combine the straight-duct inertial lift (figure \ref{fig:straight_CL_Re_3panel}) and the baseline Stokes Dean drag (figure \ref{fig:Dean_uhat_profile_2panel}) in \eqref{eq:nondim_C_eta}--\eqref{eq:nondim_dC_zeta} with $\boldsymbol{C}_{\mathrm{res}}^\perp = \boldsymbol{0}$.
In the radial direction, adding the positive outward Dean drag $\frac{3\pi}{4}\kappa\,\hat{u}_\eta^\perp(\eta^*, 0)$ increases $C_\eta(\eta^*, 0)$ and shifts the stable equilibrium $\eta_{\mathrm{eq}}^*$ towards the duct centre, as shown in figure \ref{fig:superposition_stability_2panel}(a) for $\Rey = 100$.
At a critical value $\kappa = \kappa_{\mathrm{crit}}$, the minimum of $C_\eta(\eta^*, 0)$ becomes tangent to $C_\eta = 0$ (open circle), where the horizontal equilibrium disappears via a saddle-node bifurcation, and no equilibrium root remains for $\kappa > \kappa_{\mathrm{crit}}$.
To characterise the proximity to this radial saddle-node bifurcation across $(\kappa, \Rey)$, we define the radial force ratio $\Gamma_\eta(\kappa, \Rey)$ at the straight-duct lift peak $\eta_{\mathrm{peak}}^*(\Rey)$ as
\begin{equation}
  \Gamma_\eta(\kappa, \Rey) \equiv \frac{F_{D,\eta}^{\mathrm{Stokes}}\big(\eta_{\mathrm{peak}}^*(\Rey), 0\big)}{\big|F_{L,\eta,\max}^{\mathrm{straight}}(\Rey)\big|} = \frac{\frac{3\pi}{4}\,\kappa\,\hat{u}_\eta^\perp\big(\eta_{\mathrm{peak}}^*(\Rey), 0\big)}{\big|C_{L,\eta,\max}^{\mathrm{straight}}(\Rey)\big|},
  \label{eq:Gamma_eta_step1}
\end{equation}
for which the saddle-node bifurcation under linear superposition is expected to occur near $\Gamma_\eta = 1$.

In contrast, figure \ref{fig:superposition_stability_2panel}(b) shows that the net vertical gradient evaluated from \eqref{eq:nondim_dC_zeta} remains negative ($\partial C_\zeta/\partial \zeta^* < 0$) across all conditions admitting a horizontal equilibrium ($\Gamma_\eta < 1$).
Although the straight-duct lift becomes vertically destabilising inside the pSS ring (figure \ref{fig:straight_CL_Re_3panel}d), the stabilising gradient of the Dean drag (figure \ref{fig:Dean_uhat_profile_2panel}b) consistently outweighs it near the Inner MEP.
Under linear superposition, the Inner MEP therefore remains vertically confined and loses stability solely through a radial saddle-node bifurcation rather than a vertical bifurcation.

\subsubsection{Comparison with free-particle curved-duct DNS}
\label{sssec:superposition_vs_dns}
\begin{figure}
  \centering
  \includegraphics[width=0.80\linewidth]{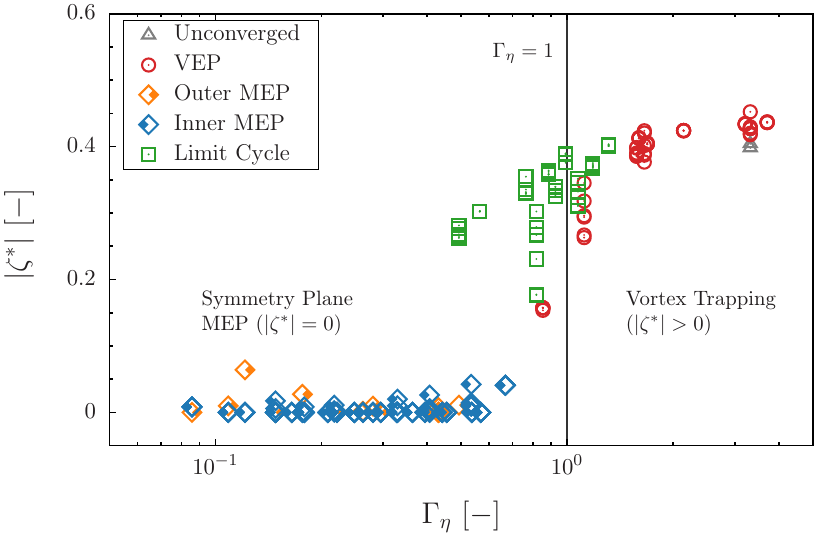}
  \caption{Bifurcation diagram of the vertical coordinate $|\zeta^*|$ from free-particle curved-duct DNS across all 48 simulation conditions (288 trajectories) plotted against the radial force ratio $\Gamma_\eta$ defined in \eqref{eq:Gamma_eta_step1}. The vertical solid line indicates the linear-superposition threshold $\Gamma_\eta = 1$. Symbols denote distinct focusing states: VEP (red circles), limit cycle (green squares), Inner MEP (blue diamonds), Outer MEP (orange diamonds), and unconverged states (grey triangles).}
  \label{fig:ALL_Gamma_bifurcation_z_log}
\end{figure}

We next test the prediction of linear superposition against the free-particle curved-duct DNS results (figure \ref{fig:ALL_Gamma_bifurcation_z_log}).

In contrast to the $\kappa$-based diagram in figure \ref{fig:bifurcation_kappa_Re}(b), where Inner MEP and vortex-trapped states overlap broadly, plotting the free-particle DNS results against $\Gamma_\eta$ substantially narrows the transition region separating symmetry-plane ($|\zeta^*| = 0$) and vortex-trapped ($|\zeta^*| > 0$) states.
All stable Inner MEP states lie below $\Gamma_\eta = 1$, whereas all conditions above $\Gamma_\eta = 1$ are vortex-trapped.
These results show that linear superposition incorporating the $\Rey$-dependence of $\boldsymbol{F}_L^{\mathrm{straight}}$ captures the overall transition reasonably well around $\Gamma_\eta = 1$.
The remaining deviation, where a limited number of vortex-trapped states still appear down to $\Gamma_\eta \approx 0.5$ (at $R_c/D = 20$ for $De = 2\text{--}5$ and across $R_c/D = 30\text{--}100$ for $De = 10$), suggests an additional outward residual contribution ($F_{\mathrm{res},\eta}^\perp > 0$).
In the following, we directly evaluate this curved-duct residual force.

\subsection{Role of the curved-duct residual force}
\label{sec:step2_outliers_verification}
Here, we evaluate the residual force components $C_{\mathrm{res},\eta}^\perp$ and $\partial C_{\mathrm{res},\zeta}^\perp/\partial \zeta^*|_{\zeta^* = 0}$ in \eqref{eq:nondim_C_eta} and \eqref{eq:nondim_dC_zeta} near the Inner MEP using curved-duct constrained-particle DNS to clarify their role in the stability of the Inner MEP.
By fixing the sphere at a single representative point slightly displaced from the symmetry plane ($\eta^* = -0.50, \zeta^* = 0.0625$) across all 48 $(R_c/D, De)$ conditions, we capture the overall sign and parameter dependence of both $C_{\mathrm{res},\eta}^\perp$ and $\partial C_{\mathrm{res},\zeta}^\perp/\partial \zeta^*|_{\zeta^* = 0}$ without mapping the entire cross section.
This small displacement has a negligible effect on $C_{\mathrm{res},\eta}^\perp$, as verified at $\zeta^* = 0$ for $R_c/D = 50$.
The vertical gradient $\partial C_{\mathrm{res},\zeta}^\perp/\partial \zeta^*|_{\zeta^* = 0}$ is evaluated by first-order differencing from $C_\zeta(\eta^*, 0) = 0$.

\begin{figure}
  \centering
  \includegraphics[width=\linewidth]{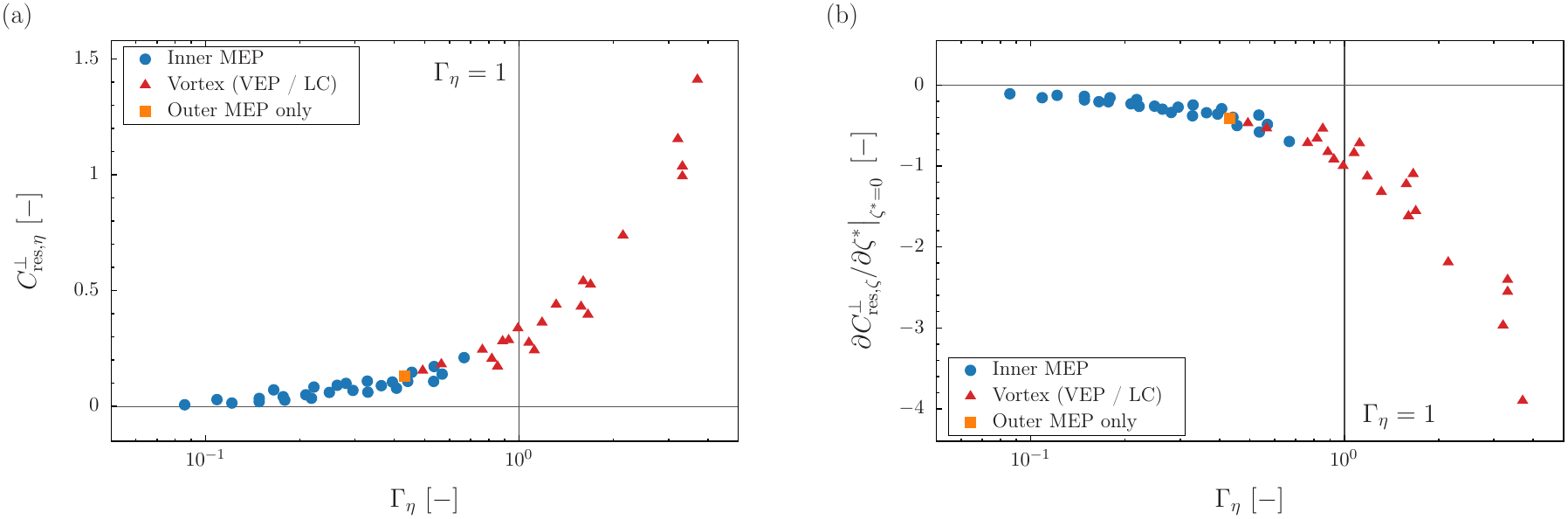}
  \caption{Direct evaluation of the curved-duct residual force components at $\eta^* = -0.50$ from curved-duct constrained-particle DNS across all 48 conditions plotted against the radial force ratio $\Gamma_\eta$: (a) radial residual force coefficient $C_{\mathrm{res},\eta}^\perp$ and (b) vertical residual force gradient $\partial C_{\mathrm{res},\zeta}^\perp/\partial \zeta^*|_{\zeta^* = 0}$. Symbols distinguish the corresponding free-particle attractors: Inner MEP (blue circles), vortex-trapped states (VEP or limit cycle, red triangles), and Outer MEP only (orange square). Vertical lines mark $\Gamma_\eta = 1$.}
  \label{fig:sec43_residual_vs_Gamma_2panel}
\end{figure}

Figure \ref{fig:sec43_residual_vs_Gamma_2panel} presents the resulting radial and vertical residual components plotted against $\Gamma_\eta$, matching the horizontal axis of figure \ref{fig:ALL_Gamma_bifurcation_z_log}.
In figure \ref{fig:sec43_residual_vs_Gamma_2panel}(a), the radial residual force is strictly positive ($C_{\mathrm{res},\eta}^\perp > 0$) across all 48 conditions and increases monotonically with $\Gamma_\eta$, acting in the outward direction to weaken radial stability more strongly at larger $\Gamma_\eta$.
This systematic outward contribution is expected to lower the critical $\Gamma_\eta$ for the disappearance of the Inner MEP, providing a consistent explanation for the vortex-trapped states observed below $\Gamma_\eta = 1$ in figure \ref{fig:ALL_Gamma_bifurcation_z_log}.
In contrast, figure \ref{fig:sec43_residual_vs_Gamma_2panel}(b) shows that the vertical residual gradient is strictly negative ($\partial C_{\mathrm{res},\zeta}^\perp/\partial \zeta^*|_{\zeta^* = 0} < 0$) across all 48 conditions, acting in the stabilising direction towards $\zeta^* = 0$.
Vertical stability is therefore even stronger in the full curved-duct flow than predicted by linear superposition (figure \ref{fig:superposition_stability_2panel}b), confirming that the disappearance of the Inner MEP is governed by radial ($\eta$) destabilisation rather than vertical ($\zeta$) destabilisation.

Regarding the physical origin of the positive radial residual force $C_{\mathrm{res},\eta}^\perp > 0$, centrifugal distortion of the undisturbed primary axial flow can be ruled out, because the single-phase curved-duct DNS (\S \ref{ssec:undisturbed_flow}) shows that the axial velocity profile deviates negligibly from the straight-duct Poiseuille flow within the present $De$ range.
Likewise, finite-size velocity averaging in the sense of Fax\'en's first law cannot explain $C_{\mathrm{res},\eta}^\perp > 0$, since the outward secondary velocity $u_{\mathrm{PF},\eta}$ attains a local maximum along the symmetry plane $\zeta^* = 0$ and curvature averaging over the sphere surface would therefore reduce the outward drag ($C_{\mathrm{res},\eta}^\perp < 0$).
Instead, both $C_{\mathrm{res},\eta}^\perp > 0$ and $\partial C_{\mathrm{res},\zeta}^\perp/\partial \zeta^*|_{\zeta^* = 0} < 0$ are consistent with wall-confinement drag enhancement of the secondary Dean flow around the finite-sized sphere ($\varepsilon = 0.2$), as well as finite-$\Rey$ nonlinear convective coupling between the particle disturbance and the transverse secondary flow, such as Saffman-like lift induced by cross-stream slip in the primary shear.
As suggested by the growth of the residual force at $\Gamma_\eta > 1$ (figure \ref{fig:sec43_residual_vs_Gamma_2panel}), similar finite-size and finite-$\Rey$ residual effects may also influence the other attractor transitions observed in \S \ref{sec:results}.
However, quantitatively separating these coupled nonlinear mechanisms is inherently challenging and lies beyond the scope of the present study.

\section{Conclusions}
\label{sec:conclusions}
We have performed direct numerical simulations based on an immersed boundary method to investigate the inertial focusing and bifurcation dynamics of a neutrally buoyant rigid sphere of finite size in curved square duct flows.
We examined both the validity limits of small-particle asymptotic theories and the emergence of nonlinear attractor dynamics for a finite blockage ratio of $\varepsilon = d/D = 0.2$.

First, benchmark comparisons for a relatively small particle ($\varepsilon = 0.1$) against the asymptotic model of \citet{ha2022dynamics} confirmed quantitative agreement in the inertia-dominated ($\kappa = 1$) and vortex-dominated ($\kappa = 200$) limits, while revealing a qualitative discrepancy in the intermediate regime ($\kappa = 25$).
Whereas the asymptotic model predicts single-point focusing at the Inner MEP at $\kappa = 25$, the full DNS demonstrated that nonlinear coupling between fluid inertia and secondary Dean vortices sustains a periodic limit cycle, indicating a substantial shift in the bifurcation boundaries even at $\varepsilon = 0.1$.

Second, systematic parametric simulations for a finite-sized particle ($\varepsilon = 0.2$) over $R_c/D \in [5, 250]$ and $De \in [2, 10]$ revealed four distinct attractor regimes, namely stationary trapping at a vortex-induced equilibrium position (VEP) near the Dean vortex core under strong curvature, periodic limit cycle oscillations at moderate curvature and high $De$, single-point focusing at the Inner MEP at moderate and weak curvature, and bistable coexistence of Inner and Outer MEPs on the horizontal symmetry plane depending on the initial particle position at weak curvature.
In contrast to the small-particle asymptotic theory governed solely by the geometric parameter $\kappa$, finite particle size and finite $De$ cause the disappearance of the Top and Bottom MEPs, the extension of the Outer MEP to smaller curvature radii with increasing $De$, and the progressive contraction of periodic limit cycles into the stationary VEP at high curvature.

Third, to clarify the physical mechanism governing the transition from the Inner MEP to vortex-trapped states (limit cycles and the VEP), we formulated a linear stability framework along the horizontal symmetry plane and decomposed the cross-sectional hydrodynamic force into the inertial lift in a straight duct at finite $\Rey$, point-particle Stokes Dean drag, and a curved-duct residual force.
Constrained-particle DNS in a straight duct showed that the inward lift weakens monotonically with $\Rey$ and its peak shifts towards the duct centre at higher $\Rey$, and linear superposition predicts that the Inner MEP disappears via a radial saddle-node bifurcation near $\Gamma_\eta = 1$ rather than vertical destabilisation.
Organising the free-particle DNS by $\Gamma_\eta(\kappa, \Rey)$ substantially narrows the transition region compared with $\kappa$ alone, although a subset of vortex-trapped states still occurs below $\Gamma_\eta = 1$.
Constrained-particle DNS in curved ducts near the Inner MEP further revealed that the radial residual force is systematically outward ($C_{\mathrm{res},\eta}^\perp > 0$) and grows with $\Gamma_\eta$, consistent with the transition occurring below $\Gamma_\eta = 1$.
In contrast, the vertical residual gradient remains stabilising ($\partial C_{\mathrm{res},\zeta}^\perp/\partial \zeta^*|_{\zeta^* = 0} < 0$), confirming radial destabilisation as the primary mechanism of Inner MEP disappearance.

Clarifying the physical origin of the curved-duct residual force and the mechanisms governing the remaining finite-size transitions, including the transition between periodic limit cycles and the stationary VEP, the stability boundary of the Outer MEP, and the disappearance of the Top and Bottom MEPs, remains an important subject for future work.
Extending the present study to wider ranges of blockage ratio $\varepsilon$, higher Dean numbers, and deformable particles, as well as formulating compact predictive relations incorporating the $\Rey$-dependence of inertial lift, will further broaden the scope of this framework.
Overall, these findings provide a fundamental hydrodynamic basis for understanding finite-size and finite-inertia effects in curved microchannels and offer practical guidelines for predicting focusing states in inertial microfluidic devices beyond small-particle asymptotic models.

\begin{bmhead}[Acknowledgements.]
YH was supported by JST SPRING, Grant Number JPMJSP2138.
KS was supported by JSPS KAKENHI Grant Number JP26K00873 and the RIKEN-MOST Priority Program for Intergovernmental International Cooperation in Science, Technology and Innovation (2025YFE0107500).
Part of the results was obtained using the supercomputer Fugaku at the RIKEN R-CCS through the HPCI System Research Project (Project ID: hp250282, hp260296), the supercomputing system HOKUSAI Big Waterfall 2 at the Information Systems Division, RIKEN, and OCTOPUS at D3 Center, The University of Osaka.
During the preparation of this manuscript, the authors used Google Gemini to assist with language editing and improving readability. The authors reviewed and edited all content and take full responsibility for the accuracy and integrity of the final manuscript.
\end{bmhead}

\begin{bmhead}[Declaration of interests.]
The authors report no conflict of interest.
\end{bmhead}

\begin{appen}

\section{Validation of the secondary Dean flow in a pure fluid}
\label{app:validation}
Prior to simulating particle-laden flows, we validated the accuracy of the curved-duct flow solver for a single-phase (pure fluid) flow without particles.
Since cross-sectional particle migration in curved ducts is driven directly by the secondary Dean vortices, accurately reproducing the secondary flow velocity field is essential.
We therefore compare our numerical results against the benchmark numerical solutions of \citet{harding2022new} and the experimental measurements of \citet{bayat2017semi} for the cross-sectionally averaged secondary flow velocity in a curved square duct.

We consider a curved square duct with $R_c/D = 50/3$ ($\lambda = 0.06$) and a cross-sectional grid resolution of $N_\eta \times N_\zeta = 64 \times 64$, varying the constant driving pressure gradient over $De \lesssim 75$, where $\Rey = UD/\nu$ and $De = \Rey\sqrt{\lambda/2}$ are evaluated from the resulting bulk mean streamwise velocity $U$.
In addition to the three-dimensional (3D) simulations with periodic streamwise boundary conditions, two-dimensional (2D) streamwise-invariant cross-sectional simulations were also performed for comparison.

Following \citet{harding2022new}, the strength of the secondary flow is quantified by normalising the cross-sectionally averaged secondary flow speed $U^\perp$ as
\begin{equation}
  \hat{U}^\perp = \frac{U^\perp}{\dfrac{2\mu}{\rho D}De^2} = \frac{U^\perp}{\lambda \Rey U}. \label{eq:hatV_ave}
\end{equation}
Figure \ref{fig:Validate_PureFluid_vsHarding}(left) compares $\hat{U}^\perp$ obtained from the present 3D periodic and 2D cross-sectional calculations with the numerical benchmark of \citet{harding2022new} and the experimental data of \citet{bayat2017semi}.
The present 3D and 2D results are in excellent agreement with each other as well as with the reference numerical and experimental benchmarks across the entire range of $De$, confirming that the periodic streamwise boundary condition and cylindrical-coordinate discretisation accurately capture the secondary Dean flow.
Furthermore, figure \ref{fig:Validate_PureFluid_vsHarding}(right) shows the grid convergence of $\hat{U}^\perp$ for the 2D cross-sectional calculation across three grid resolutions ($N_\eta \times N_\zeta = 64 \times 64$, $128 \times 128$, and $256 \times 256$).
The results across all three resolutions agree closely over the entire $De$ range, confirming that a cross-sectional resolution of $64 \times 64$ or finer is fully converged for resolving the Dean vortices.

\begin{figure}
  \centering
  \includegraphics[width=0.49\linewidth]{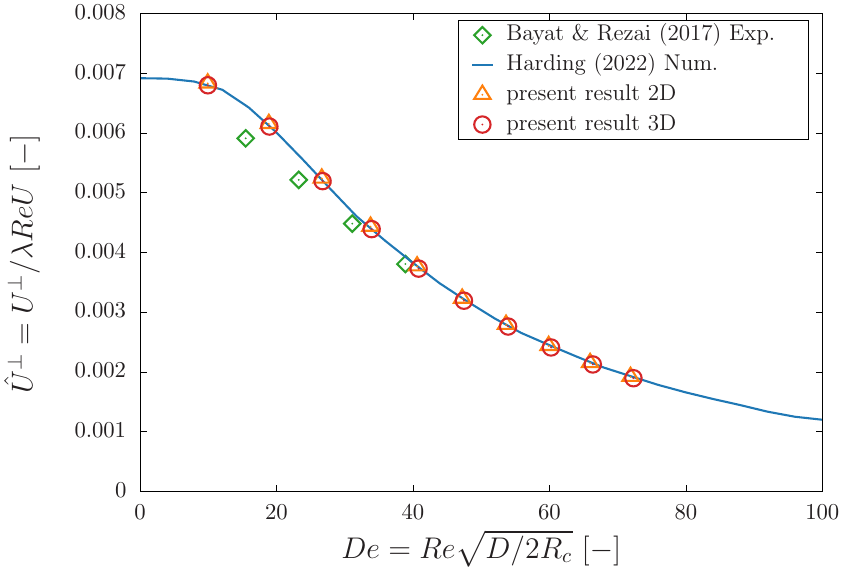}
  \hfill
  \includegraphics[width=0.49\linewidth]{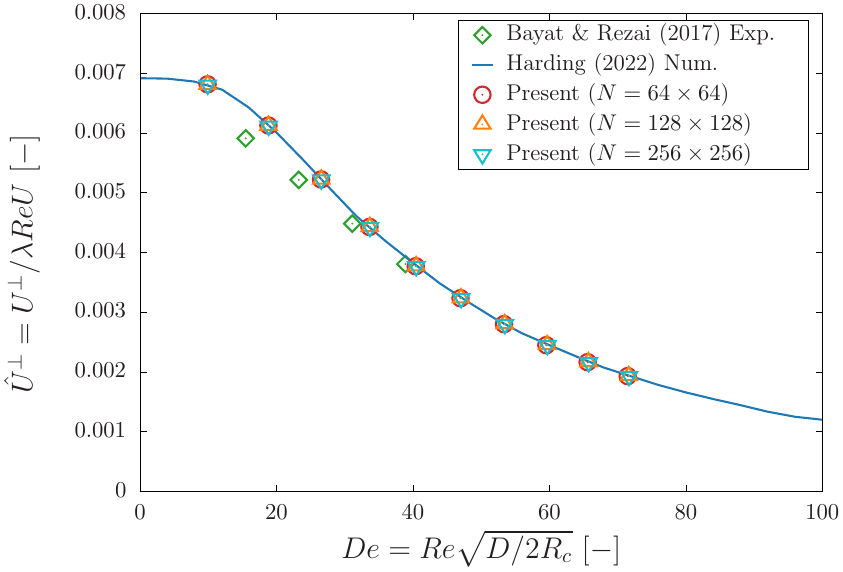}
  \caption{Validation of the secondary flow velocity in a curved square duct at $R_c/D = 50/3$ ($\lambda = 0.06$), plotting the normalised average secondary flow speed $\hat{U}^\perp$ against the Dean number $De$. Left: comparison of the present 3D periodic results (red circles) and 2D cross-sectional results (orange triangles) at $N_\eta \times N_\zeta = 64 \times 64$ with the numerical benchmark of \citet{harding2022new} (blue line) and experimental measurements of \citet{bayat2017semi} (green diamonds). Right: grid convergence of the 2D cross-sectional results across $N_\eta \times N_\zeta = 64 \times 64$, $128 \times 128$, and $256 \times 256$.}
  \label{fig:Validate_PureFluid_vsHarding}
\end{figure}

\section{Immersed boundary method in cylindrical coordinates}
\label{app:ibm_cylindrical}
In the immersed boundary method (IBM) formulation for a neutrally buoyant rigid sphere ($\rho_s = \rho_f = \rho$) based on \citet{kajishima2001Turbulence} and detailed in Appendix A of \citet{hirohata2025experimental}, the fluid--particle coupling force $\boldsymbol{f}_p$ satisfies exact conservation of linear and angular momentum over the particle volume,
\begin{equation}
  \int_V \boldsymbol{f}_p \, \mathrm{d}V = \boldsymbol{0}, \qquad
  \int_V (\boldsymbol{x} - \boldsymbol{x}_p) \times \boldsymbol{f}_p \, \mathrm{d}V = \boldsymbol{0}.
  \label{eq:ibm_momentum_conservation}
\end{equation}
In a curved duct discretised in cylindrical coordinates $(\xi, \eta, \zeta)$, however, the local unit basis vectors $(\boldsymbol{e}_\xi, \boldsymbol{e}_\eta, \boldsymbol{e}_\zeta)$ rotate spatially along the streamwise coordinate $\xi$.
Directly volume-averaging the cylindrical velocity components $(u_\xi, u_\eta, u_\zeta)$ over the finite sphere volume would therefore violate \eqref{eq:ibm_momentum_conservation}.
To preserve momentum conservation strictly, the fluid governing equations and volume integrals are evaluated on the cylindrical staggered grid, while the particle kinematics ($\boldsymbol{x}_p$, $\boldsymbol{v}_p$, $\boldsymbol{\omega}_p$) and rigid-body velocity $\boldsymbol{u}_p$ are evaluated in the fixed global Cartesian frame $(x, y, z)$ through coordinate transformations between the cylindrical and Cartesian frames.

Let the phase-volume average of any field $f$ over the particle region be evaluated in cylindrical coordinates retaining the metric Jacobian $h = 1 + \eta/R_c$,
\begin{equation}
  \langle f \rangle_p = \frac{\int_V \alpha f \, \mathrm{d}V}{\int_V \alpha \, \mathrm{d}V}, \qquad
  \Delta V_{i,j,k} = h_j \Delta\xi \Delta\eta \Delta\zeta.
  \label{eq:ibm_volume_avg}
\end{equation}
Using the coordinate mapping \eqref{eq:coord_cyl_to_cart} with $\theta = \xi/R_c$, the direction cosines $a_{iJ} = \boldsymbol{e}_i \cdot \boldsymbol{e}_J$ relating Cartesian components ($i \in \{x, y, z\}$) and cylindrical components ($J \in \{\xi, \eta, \zeta\}$) are given by
\begin{equation}
  a_{x\xi} = -\sin\theta, \quad a_{y\xi} = \cos\theta, \quad a_{x\eta} = \cos\theta, \quad a_{y\eta} = \sin\theta, \quad a_{z\zeta} = 1,
  \label{eq:direction_cosines}
\end{equation}
with all remaining components equal to zero.

At each time step, the unforced intermediate velocity $\hat{u}_J$ ($J \in \{\xi, \eta, \zeta\}$) is first computed on the cylindrical staggered grid using the SMAC algorithm, regarding the entire domain as a fluid.
Applying the explicit second-order Adams--Bashforth scheme to the viscous term $\boldsymbol{\nabla} \cdot \boldsymbol{\tau}$ avoids unphysical time-step-dependent viscous stresses inside the rigid particle during this step.
Next, the particle centroid is advanced in Cartesian coordinates via the second-order Adams--Bashforth scheme,
\begin{equation}
  \boldsymbol{x}_p^{n+1} = \boldsymbol{x}_p^n + \Delta t \left(\frac{3}{2}\boldsymbol{v}_p^n - \frac{1}{2}\boldsymbol{v}_p^{n-1}\right),
  \label{eq:ibm_xp_update}
\end{equation}
and mapped back to cylindrical coordinates $(\xi_p^{n+1}, \eta_p^{n+1}, \zeta_p^{n+1})$ via \eqref{eq:coord_cyl_to_cart} to update the rigid volume fraction $\alpha^{n+1}$ on the cylindrical grid.

To obtain the particle translational velocity $\boldsymbol{v}_p^{n+1}$ in the global Cartesian frame, $\hat{u}_J$ is projected onto the Cartesian basis via $a_{iJ}$ and volume-averaged over the particle using \eqref{eq:ibm_volume_avg} with $\alpha^{n+1}$,
\begin{equation}
  v_{p,i}^{n+1} = \langle a_{iJ} \hat{u}_J \rangle_p,
  \label{eq:ibm_vp_cart}
\end{equation}
where summation over $J \in \{\xi, \eta, \zeta\}$ is implied and each cylindrical component $\hat{u}_J$ is weighted by its face-centred rigid volume fraction $\alpha_J^{n+1}$ on the staggered grid.
Letting $\boldsymbol{r}_p = \boldsymbol{x} - \boldsymbol{x}_p^{n+1}$ denote the relative position vector in Cartesian coordinates and $r_p = |\boldsymbol{r}_p|$, spherical symmetry allows the moment of inertia to be treated as a scalar $I_p = \rho \int_V \alpha^{n+1} (r_p^2 - r_{p,i}^2)\,\mathrm{d}V$ (no sum on $i$), yielding the Cartesian rotational velocity components
\begin{equation}
  \omega_{p,i}^{n+1} = \frac{\langle \epsilon_{ijk} r_{p,j} (a_{kJ} \hat{u}_J - v_{p,k}^{n+1}) \rangle_p}{\langle r_p^2 - r_{p,i}^2 \rangle_p} \qquad (\text{no sum on } i),
  \label{eq:ibm_omegap_cart}
\end{equation}
where $\epsilon_{ijk}$ is the Levi-Civita symbol.
The rigid-body velocity $\boldsymbol{u}_p^{n+1} = \boldsymbol{v}_p^{n+1} + \boldsymbol{\omega}_p^{n+1} \times \boldsymbol{r}_p$ is then reconstructed in Cartesian components and projected back onto the cylindrical staggered grid using $a_{iJ}$,
\begin{equation}
  u_{p,J}^{n+1} = a_{iJ} \left( v_{p,i}^{n+1} + \epsilon_{ijk} \omega_{p,j}^{n+1} r_{p,k} \right).
  \label{eq:ibm_up_cyl}
\end{equation}
The cylindrical IBM coupling force and the updated velocity field at time level $n+1$ are evaluated as
\begin{equation}
  f_{p,J} = \rho \frac{\alpha_J^{n+1} (u_{p,J}^{n+1} - \hat{u}_J)}{\Delta t}, \qquad
  u_J^{n+1} = \hat{u}_J + \frac{\Delta t}{\rho} f_{p,J}.
  \label{eq:ibm_fp_update}
\end{equation}
By construction, evaluating $\boldsymbol{v}_p^{n+1}$ and $\boldsymbol{\omega}_p^{n+1}$ via \eqref{eq:ibm_vp_cart} and \eqref{eq:ibm_omegap_cart} in the global Cartesian frame before projecting $\boldsymbol{u}_p^{n+1}$ back to cylindrical components in \eqref{eq:ibm_up_cyl} ensures that \eqref{eq:ibm_momentum_conservation} is satisfied identically despite the spatial curvature of the cylindrical grid.
Finally, when the streamwise coordinate of the particle centroid is held fixed at $\xi_p = 0$ in the periodic domain (\S \ref{ssec:discretization}), transforming to a frame rotating at the angular velocity of the particle centroid replaces the advection velocity by $\boldsymbol{u}_a = \boldsymbol{u} - (v_{p,\xi} h / h_p)\boldsymbol{e}_\xi$ (where $h_p = 1 + \eta_p/R_c$), and the resulting frame-rotation terms cancel the shift in the curvature terms, leaving the Coriolis and centrifugal accelerations in \eqref{eq:adv_xi}--\eqref{eq:adv_eta} form-invariant.

\end{appen}\clearpage

\bibliographystyle{jfm}
\bibliography{jfm_hirohata}

\end{document}